\documentclass[%
preprint,
superscriptaddress,
 amsmath,amssymb,
 aps, physrev,
]{revtex4-2}

\usepackage{graphicx}% Include figure files
\usepackage{dcolumn}% Align table columns on decimal point
\usepackage{bm}% bold math
\usepackage{fix-cm}
\usepackage{hyperref}
\usepackage{acronym} 
\acrodef{STEPS}{Stated Policies Scenario}
\acrodef{NZE}{Net Zero Emissions}
\acrodef{LES}{Large Eddy Simulation}
\acrodef{DES}{Detached Eddy Simulation}
\acrodef{AL}{Actuator Line}
\acrodef{RANS}{Reynolds-Averaged Navier--Stokes}
\acrodef{RST}{Reynolds Stress Tensor}
\acrodef{CPU}{Central Processing Unit}
\acrodef{TKE}{Turbulent Kinetic Energy}
\acrodef{SpaRTA}{Sparse Regression of Turbulent Stress Anisotropy}
\acrodef{SST}{Shear Stress Transport}
\acrodef{CNBL}{Conventionally Neutral Boundary Layer}
\acrodef{TNBL}{Truly Neutral Boundary Layer}
\acrodef{CFD}{Computational Fluid Dynamics}
\acrodef{BC}{Boundary Condition}
\acrodef{RMSE}{Root Mean Squared Error}
\acrodef{MAE}{Mean Absolute Error}
\acrodef{MSE}{Mean Squared Error}
\acrodef{ABL}{Atmospheric Boundary Layer}
\acrodef{SGS}{Subgrid-Scale}
\acrodef{NS}{Navier--Stokes}
\acrodef{GS}{Graduate School}
\acrodef{EARSM}{Explicit Algebraic Reynolds Stress Model}
\acrodef{LEVM}{Linear Eddy Viscosity Model}
\acrodef{NLEVM}{Nonlinear Eddy Viscosity Model}
\acrodef{ML}{Machine Learning}
\acrodef{NN}{Neural Network}
\acrodef{EN}{Elastic Net}
\acrodef{Re}[$\mathit{Re}$]{Reynolds number}
\acrodef{KAN}{Kolmogorov--Arnold Network}
\acrodef{KART}{Kolmogorov--Arnold Representation Theorem}
\acrodef{DAFoam}{Discrete Adjoint for OpenFOAM}
\acrodef{OpenFOAM}{Open Field Operation and Manipulation}
\acrodef{DNS}{Direct Numerical Simulation}
\acrodef{AD}{Automatic Differentiation}
\acrodef{IPOPT}{Interior Point OPTimizer}
\acrodef{GMRES}{Generalized Minimal Residual}
\acrodef{ILU}{Incomplete Lower-Upper}
\acrodef{LU}{Lower-Upper}
\acrodef{TBNN}{Tensor Basis Neural Network}
\acrodef{TBKAN}{Tensor Basis Kolmogorov--Arnold Network}
\acrodef{TBRF}{Tensor Basis Random Forest}
\acrodef{DNN}{Deep Neural Network}
\acrodef{FIML}{Field Inversion and Machine Learning}
\acrodef{GEP}{Gene Expression Programming}
\acrodef{MLP}{Multilayer Perceptron}
\acrodef{FISR}{Field Inversion and Symbolic Regression}
\acrodef{EQL}{Equation Learner}
\acrodef{SiLU}{Sigmoid Linear Unit}
\acrodef{ReLU}{Rectified Linear Unit}
 
\usepackage{booktabs}
\usepackage{multirow}
\usepackage{siunitx}
\usepackage{array}
\begin{document}

% \preprint{APS/123-QED}

\title{\textbf{Kolmogorov--Arnold networks for RANS turbulence modeling: \\A posteriori training for closed-form corrections} 
}

\author{Kherlen Jigjid}
\email{Contact author: k.jigjid@tudelft.nl}
\affiliation{
Aerodynamics, Faculty of Aerospace Engineering, Delft University of Technology,\\Kluyverweg 2, 2629 HS Delft, Netherlands
}

\author{Nguyen Anh Khoa Doan}
\affiliation{
Department of Aeronautics, Imperial College London,\\SW7 2AZ London, United Kingdom
}

\author{Richard P. Dwight}%
\email{Contact author: r.p.dwight@tudelft.nl}
\affiliation{
Aerodynamics, Faculty of Aerospace Engineering, Delft University of Technology,\\Kluyverweg 2, 2629 HS Delft, Netherlands
}

\date{\today}% It is always \today, today,

\begin{abstract}
Data-driven corrections to \ac{RANS} turbulence models can be trained \textit{a posteriori} using adjoint gradients, but this approach has largely been limited to black-box models such as \acp{NN}. We propose a framework that combines \textit{a posteriori} training of a \ac{KAN} with subsequent compression and symbolic extraction to obtain a closed-form turbulence correction. The framework is applied to the \ac{TKE} production term in the $k$--$\omega$ \ac{SST} model, using only two flow invariants as inputs. The \ac{KAN} is trained on one parameterized periodic hill geometry and evaluated on four others with unseen hill steepness, all at $Re = 5600$. It improves the baseline velocity and \ac{TKE} predictions, despite being trained using only velocity-gradient features, and performs comparably to an \ac{NN} trained with the same adjoint-based procedure. The resulting symbolic model consists of three univariate functions with 11 coefficients and produces practically identical flow predictions to the original \ac{KAN}, including on unseen geometries. Both models improve upon the baseline for most geometries, although their accuracy deteriorates on the steepest hill. These results demonstrate that parsimonious symbolic corrections to turbulence models can be discovered through \textit{a posteriori} training of a \ac{KAN} using adjoint gradients.
\end{abstract}

\keywords{RANS, interpretable data-driven turbulence modeling, Kolmogorov--Arnold Networks, adjoint-based optimization}
                              
\maketitle

% ==================== Include sections ====================
\acresetall
\section{Introduction}\label{sec: Introduction}

% CFD -> RANS -> need models
\ac{RANS} simulation remains a widely used \ac{CFD} approach in engineering applications, as it balances computational cost and accuracy, particularly for flows at high \ac{Re} \citep{Paola2024}. The \ac{RST} in the \ac{RANS} equations requires a closure model, and two-equation models are a common choice. They are complete models, i.e. no flow-dependent quantities need to be prescribed \citep{Pope2000, Wilcox2006Book}. Their predictive accuracy, however, is limited by model-form errors, and no single set of coefficients suits all flow configurations \citep{Duraisamy2019}. Consequently, it is often necessary to modify the model formulation or recalibrate the coefficients for specific flow cases. Traditionally, these modifications have been guided by intuition, consistency with known asymptotic turbulence states, and empirical evidence \citep{Leschziner2015_textbook}.

% RANS -> ML
In recent years, the increased availability of high-fidelity data from simulations such as \ac{DNS} and \ac{LES}, as well as from experiments, has enabled \ac{ML} methods to provide an alternative route for improving \ac{RANS} closures. Depending on how the learned correction is represented, these methods can be broadly divided into \textit{black-box} and \textit{open-box} models, with the distinction being whether the correction can be expressed in closed form \citep{Paola2024}.

% Data-driven RANS modeling: blackbox
Among these, black-box models, such as \acp{NN} and decision-tree ensembles, can represent complex nonlinear mappings. For instance, \citet{Ling2016} and \citet{Kaandorp2020} proposed the \ac{TBNN} and \ac{TBRF}, respectively, to correct the \ac{RST} anisotropy of the baseline $k$--$\varepsilon$ \citep{Launder1974} and $k$--$\omega$ \citep{Wilcox1988} models. Both learn the coefficients of Pope's tensor basis as functions of invariant flow features \citep{Pope1975}, thereby satisfying the invariance properties by construction. These approaches improved the prediction of \ac{RST} anisotropy and the mean flow in challenging cases, including secondary flow in a square duct and separation over periodic hills. Despite these improvements, black-box models are generally difficult to interpret and implement in \ac{CFD} solvers and may lack numerical stability.

% Data-driven RANS modeling: openbox
In contrast, open-box approaches express the learned correction in closed form. Two such approaches, both based on variants of the $k$--$\omega$ \ac{SST} \citep{Menter1994} model, are \ac{GEP} and \ac{SpaRTA}. \citet{Weatheritt2016} introduced a tensorial \ac{GEP} framework to correct the \ac{RST} anisotropy. The resulting models improved predictions on an unseen periodic hill geometry, and two independently discovered high-performing models exhibited similar mathematical forms despite the non-deterministic search. To provide a deterministic alternative, \citet{Schmelzer2019} introduced \ac{SpaRTA}, which uses sparsity-promoting regression to identify corrections to both the \ac{RST} anisotropy and the residual of the \ac{TKE} equation from a predefined library of candidate functions. The resulting models improved predictions across separated flows and for an unseen periodic hill case at a \ac{Re} well above the training range, with some selected models consisting of only a single term. Nevertheless, the representational space of both approaches must be prescribed to some extent. \ac{GEP} is constrained by the available mathematical operators, whereas \ac{SpaRTA} is restricted to terms contained in its predefined candidate library. 

% Data-driven RANS modeling: a priori
Regardless of how the correction is represented, data-driven \ac{RANS} approaches can also be distinguished by how they are trained. All methods discussed above use \textit{a priori} training, in which the model is fitted to precomputed input--target pairs outside the \ac{CFD} solver \citep{Sanderse2024_review}. This makes training inexpensive, since it does not require repeated \ac{CFD} simulations. However, this decoupling can introduce inconsistencies. In \citet{Ling2016} and \citet{Kaandorp2020}, the inputs were computed from the baseline \ac{RANS} mean flow and the targets from \ac{DNS} statistics, introducing a \ac{RANS}--\ac{DNS} inconsistency that can degrade the coupled \ac{CFD} prediction \citep{Duraisamy2019, Duraisamy2021}. \citet{Schmelzer2019} addressed this with the $k$-corrective-frozen-\ac{RANS} approach, extracting target corrections as residuals of the baseline turbulence model evaluated on frozen high-fidelity fields. Even with this treatment, two challenges remain in \textit{a priori} training: a low training error obtained outside the \ac{CFD} solver does not guarantee accurate or convergent predictions once the correction is coupled to the solver, and the target correction may not be learnable from the chosen input features \citep{Holland2019}. The latter highlights the need for careful selection of input features, for instance, features derived from the \ac{TKE} budget \citep{Buchanan2026}.

% Data-driven RANS modeling: \red{\textit{a posteriori}}
\textit{A posteriori} training addresses these issues by coupling model training directly with the \ac{CFD} simulation, at higher computational cost \citep{Sanderse2024_review}. At each training step, the model predicts a correction from the current flow field, the \ac{CFD} solver recomputes the flow with this correction, and the resulting solution is compared with reference data to update the model parameters. The key question then becomes how to update the model parameters efficiently in a direction that reduces the training objective.

The most straightforward approach is gradient-free optimization, which avoids sensitivity calculations. \citet{Zhao2020_gene_cfd_loop_grad_free} used this approach with \ac{GEP}, evaluating candidate expressions in the \ac{RANS} solver and evolving the best-performing ones over successive generations. Since the update direction is not known explicitly, convergence to an optimal model can be slow and unreliable. 

Alternatively, sensitivities of the training objective with respect to the model parameters can be used to determine the update direction. Finite differences provide the simplest way to obtain these sensitivities but require an additional simulation for each parameter, making them prohibitive for models with many parameters \citep{Martins2021_mdobook}. Ensemble methods reduce this cost by extracting the required information from a small ensemble of perturbed simulations. The ensemble can be used either to approximate the \ac{RANS} sensitivities, which are then combined with backpropagation through an \ac{NN} \citep{Strofer2021_ensemble_grad_online}, or to update the \ac{NN} parameters directly with an ensemble Kalman method \citep{Zhang2022_KalmanEnsemble}. All of the approaches above are non-intrusive and treat the \ac{CFD} solver as a black box, so they can be applied to existing solvers without code modification. However, they require multiple simulations per update, and this number grows with the number of parameters or with the ensemble size needed for accurate sensitivities.

Adjoint methods provide the gradient of the discretized system at the cost of an additional linear solve, largely independent of the number of model parameters \citep{He2020}. In data-driven \ac{RANS} modeling, \citet{Parish2016} used an adjoint method in \ac{FIML} to infer a spatial correction field. \citet{Holland2019} and \citet{Strofer2021_NN_FIML_online} extended this idea by directly training \acp{NN} embedded in the \ac{RANS} solver using adjoint gradients. This approach, however, presents two main challenges. First, adjoint implementation is intrusive and requires substantial solver-specific development. Second, adjoint-based training can directly optimize only continuous model parameters for which derivatives can be defined. \acp{NN} satisfy this naturally, whereas symbolic methods are less straightforward, since \ac{GEP} changes the model structure through discrete operations and library-based methods optimize coefficients only within a predefined structure.

% symbolic + adjoint -> research gap
The discussion above thus points to an open-box model for interpretability, \textit{a posteriori} training for consistency with the solver, and adjoint gradients for accurate and efficient parameter updates. Combining all three in a single model is, however, not straightforward, since adjoint gradients require continuous model parameters, whereas symbolic models are typically obtained by a discrete search.

% Symbolic + adjoint: existing studies
Symbolic models have nevertheless been combined with adjoint-based methods. \citet{Wu2023_PySR_DAFoam} introduced \ac{FISR}, an \textit{a priori} approach in which a multiplicative correction field to the destruction term in the $\omega$-equation of the $k$--$\omega$ \ac{SST} model is first inferred by adjoint-based field inversion and a symbolic expression is then fitted to this field with PySR \citep{Cranmer2023_pysr}. In \ac{FISR}, the field inversion was performed with \ac{DAFoam} \citep{He2018, He2020}, an open-source design-optimization framework in which the discrete adjoint is already implemented for several OpenFOAM solvers and turbulence models. \citet{Jiazhe2026_FISR_EQL} extended this approach to \textit{a posteriori} training with \ac{DAFoam}, using an \ac{EQL} network, a \ac{MLP}-like network with prescribed operators as activation functions. Since its weights are continuous, the network can be embedded directly in the adjoint loop. However, the choice of operators is limited, because those that can become singular, for example through a vanishing denominator, may destabilize the training.

% KAN as a remedy
\acp{KAN} \citep{Liu2025} may offer a way to address this limitation. They are a recently proposed alternative to the \ac{MLP} in which the fixed activation functions are replaced by trainable univariate functions parameterized by B-splines. Since these functions have continuous parameters, a \ac{KAN} can be trained \textit{a posteriori} with adjoint gradients in the same manner as an \ac{NN}. Moreover, each of these functions can be replaced by a symbolic function after training, so that no symbolic operators need to be prescribed during training and a trained \ac{KAN} can be converted into a closed-form model. In an \textit{a priori} setting, \acp{KAN} have been applied to \ac{RANS} turbulence modeling by \citet{McConkey2025_TBKAN} and \citet{Kalia2025_TBKAN} through the \ac{TBKAN}, in which the \ac{MLP} of a \ac{TBNN} is replaced by a \ac{KAN}. Both studies achieved accuracy close to that of the \ac{TBNN} with fewer parameters. \citet{Kalia2025_TBKAN} identified the symbolic approximation of the learned univariate functions as a direction for future work, but neither study extracted a closed-form model.

% this study
In this work, we therefore propose a framework in which a \ac{KAN} is trained \textit{a posteriori} with adjoint gradients and then converted into a closed-form correction model. The framework is applied to a multiplicative correction $\beta$ of the \ac{TKE} production term in the $k$-equation of the $k$--$\omega$ \ac{SST} model~\citep{Menter1994}. Although this model performs well in attached flows, it tends to underpredict \ac{TKE} production in separated shear layers, motivating the choice of the production term as the target of the correction. The novelty lies in combining \textit{a posteriori} training with closed-form extraction, without prescribing any symbolic operators during the adjoint-based training. Table~\ref{tab: literature} summarizes the reviewed studies and places this work among them. The proposed framework consists of three stages:
\begin{itemize}
    \item \textbf{Stage~I (\textit{a posteriori} training):} The \ac{KAN} predicts the correction from two local flow invariants inside the \ac{RANS} solver and is trained with adjoint gradients so that the corrected velocity field matches the \ac{DNS} (Sec.~\ref{subsec: Stage 1}).
    \item \textbf{Stage~II (\textit{a priori} compression):} The trained \ac{KAN} is retrained outside the solver on its own input--output data and pruned to a small network that reproduces the same correction. Unlike in conventional \textit{a priori} training, a mapping from the inputs to this target is guaranteed to exist, since the trained \ac{KAN} itself provides one (Sec.~\ref{subsec: Stage 2}).
    \item \textbf{Stage~III (symbolic extraction):} The remaining functions are replaced by symbolic functions fitted from a large library of candidates, yielding a closed-form correction (Sec.~\ref{subsec:stage3}).
\end{itemize}

% \begin{table}[b!]
%     \centering
%     % \fontsize{8.5}{11}\selectfont
%     \caption{Classification of data-driven \ac{RANS} corrections by model type and training type. For \textit{a posteriori} training, each model is followed by the method used to obtain the parameter update.}
%     \label{tab: literature}
%     \begin{tabular}{
%         >{\centering\arraybackslash}m{0.15\linewidth} |
%         m{0.35\linewidth} |
%         m{0.35\linewidth}
%     }
%     \hline
%     & \multicolumn{1}{c|}{\textit{A priori}}
%     & \multicolumn{1}{c}{\textit{A posteriori}} \\
%     \hline
%     Black-box
%     & TBNN \citep{Ling2016} \newline
%       TBRF \citep{Kaandorp2020} \newline
%       TBKAN \citep{McConkey2025_TBKAN} \newline
%       TBKAN \citep{Kalia2025_TBKAN} 
%     & NN--adjoint \citep{Holland2019} \newline
%       TBNN--adjoint \citep{Strofer2021_NN_FIML_online} \newline
%       TBNN--ensemble \citep{Strofer2021_ensemble_grad_online} \newline
%       TBNN--Kalman \citep{Zhang2022_KalmanEnsemble}
%       \\
%     \hline
%     Open-box
%     & GEP \citep{Weatheritt2016} \newline
%       SpaRTA \citep{Schmelzer2019} \newline
%       FISR \citep{Wu2023_PySR_DAFoam}
%     & GEP--gradient-free \citep{Zhao2020_gene_cfd_loop_grad_free} \newline
%       FISR-EQL--adjoint \citep{Jiazhe2026_FISR_EQL} \newline
%       \textbf{KAN--adjoint (this work)} \\
%     \hline
%     \end{tabular}
% \end{table}

\begin{table}[b]
    \centering
    \caption{Classification of data-driven \ac{RANS} corrections by model type and training type. For \textit{a posteriori} training, each model is followed by the method used to obtain the parameter update.}
    \label{tab: literature}
    \begin{ruledtabular}
    \begin{tabular}{c|l|l}
    % \hline
    & \multicolumn{1}{c|}{\textit{A priori}}
    & \multicolumn{1}{c}{\textit{A posteriori}} \\
    \hline
    \makebox[0.3\linewidth][c]{Black-box}
    & \begin{tabular}[c]{@{}p{0.35\linewidth}@{}}
        TBNN \citep{Ling2016} \\
        TBRF \citep{Kaandorp2020} \\
        TBKAN \citep{McConkey2025_TBKAN} \\
        TBKAN \citep{Kalia2025_TBKAN}
      \end{tabular}
    & \begin{tabular}[c]{@{}p{0.35\linewidth}@{}}
        NN--adjoint \citep{Holland2019} \\
        TBNN--adjoint \citep{Strofer2021_NN_FIML_online} \\
        TBNN--ensemble \citep{Strofer2021_ensemble_grad_online} \\
        TBNN--Kalman \citep{Zhang2022_KalmanEnsemble}
      \end{tabular} \\
    \hline
    \makebox[0.2\linewidth][c]{Open-box}
    & \begin{tabular}[c]{@{}p{0.35\linewidth}@{}}
        GEP \citep{Weatheritt2016} \\
        SpaRTA \citep{Schmelzer2019} \\
        FISR \citep{Wu2023_PySR_DAFoam}
      \end{tabular}
    & \begin{tabular}[c]{@{}p{0.35\linewidth}@{}}
        GEP--gradient-free \citep{Zhao2020_gene_cfd_loop_grad_free} \\
        FISR-EQL--adjoint \citep{Jiazhe2026_FISR_EQL} \\
        \textbf{KAN--adjoint (this work)}
      \end{tabular} \\
    % \hline
    \end{tabular}
    \end{ruledtabular}
\end{table}

% what is done
The framework is demonstrated on the two-dimensional parameterized periodic hill dataset of \citet{Xiao2020}, in which the hill slope is varied at a fixed $Re = 5600$. The geometry with intermediate slope is used for training, and two steeper and two gentler geometries are used to assess generalization. The trained \ac{KAN} and the symbolic model extracted from it are compared with the baseline $k$--$\omega$ \ac{SST} model, the same model corrected by field inversion, and an \ac{NN} trained with the same two inputs, adjoint procedure, and \ac{DNS} reference data. The results show that the \ac{KAN} achieves flow predictions comparable to those of the \ac{NN} and improves upon the baseline on all but the steepest geometry. The symbolic model, with only 11 coefficients, gives flow predictions practically indistinguishable from those of the \ac{KAN} on all geometries. On the steepest geometry, however, all learned models overpredict the \ac{TKE}, and the recirculation bubble reattaches too early.

% paper structure
The remainder of the paper is organized as follows. Section~\ref{sec: Methodology} presents the correction formulation, the \ac{KAN} architecture, the proposed three-stage framework, which is the main methodological contribution of this study, and the flow cases. Section~\ref{sec: Results} discusses the results and findings, and Sec.~\ref{sec: Conclusion} summarizes the conclusions. 
\section{Methodology}
\label{sec: Methodology}

This section presents the proposed correction framework, its components, and the flow cases used to demonstrate it. The governing \ac{RANS} equations and the baseline turbulence model, the correction term, and the input features used to predict it are first presented as a self-contained modeling problem, independent of any \ac{ML} method, in Sec.~\ref{subsec: Baseline Model and Correction Problem Formulation}. The \ac{ML} component of the framework, namely the \ac{KAN} architecture and its trainable parameters~\citep{Liu2025}, is then described in Sec.~\ref{subsec: Kolmogorov-Arnold Networks}. Subsequently, Sec.~\ref{subsec: Three-Stage Symbolic Model Discovery Framework} details how the \ac{KAN} is trained and converted into a closed-form correction in three stages: Stage~I (\textit{a posteriori} training with the discrete adjoint method), Stage~II (\textit{a priori} compression), and Stage~III (symbolic extraction). Finally, the periodic hill flow cases used for training and testing, their reference \ac{DNS} data~\citep{Xiao2020}, the \ac{RANS} setup, and the compared \ac{RANS} simulation types are presented in Sec.~\ref{subsec: RANS and DNS}.

\subsection{Baseline Model and Correction Problem Formulation}
\label{subsec: Baseline Model and Correction Problem Formulation}

The $k$--$\omega$ \ac{SST} model~\citep{Menter1994} serves as the baseline turbulence closure throughout this work. This section formulates the correction problem, in which a multiplicative correction $\beta$ is introduced to the \ac{TKE} production term in the $k$-equation. Specifically, $\beta$ is posed as a function of the two independent scalar invariants of the mean strain rate and rotation rate tensors, $I_1$ and $I_2$, to be learned from data.

\subsubsection{Governing Equations and $k$--$\omega$ SST Closure}
\label{subsec: Governing Equations and k-omega SST Closure}

The incompressible \ac{RANS} equations, obtained by Reynolds decomposition and time-averaging of the Navier--Stokes equations, are given by: 
\begin{align}
    \frac{\partial U_i}{\partial x_i} &= 0, 
    \label{eq:RANS_continuity} \\ 
    U_j \frac{\partial U_i}{\partial x_j} &= -\frac{1}{\rho}\frac{\partial p}{\partial x_i} 
    + \frac{\partial}{\partial x_j} \left( 2\nu S_{ij} - \tau_{ij} \right) 
    + \delta_{i1} f^{\mathrm{body}},
    \label{eq:RANS_momentum}
\end{align}
where $i,j\in\{1,2,3\}$ denote the spatial directions, with $(x_1,x_2,x_3)=(x,y,z)$ and $(U_1,U_2,U_3)=(U_x,U_y,U_z)$, and repeated indices imply summation according to the Einstein summation convention. Here, $U_i$ is the $i$-th component of the mean velocity, $\rho$ is the density, $p$ is the mean pressure, $\nu$ is the kinematic viscosity, $S_{ij} = \frac{1}{2}\left(\frac{\partial U_i}{\partial x_j} + \frac{\partial U_j}{\partial x_i}\right)$ is the mean strain rate tensor, $\tau_{ij}$ is the \ac{RST}, and $\delta_{i1} f^{\mathrm{body}}$ is a streamwise body force to drive the flow, where $\delta_{i1}$ is the Kronecker delta selecting the streamwise direction. The \ac{RST} is unclosed and is modeled via the Boussinesq hypothesis \citep{Pope2000}:
\begin{equation}
    \tau_{ij} = \frac{2}{3}k\delta_{ij} - 2\nu_t S_{ij},
    \label{eq:boussinesq}
\end{equation}
where $k$ is the \ac{TKE} and $\nu_t$ is the turbulent viscosity. 
     
In the $k$--$\omega$ SST model, $\nu_t$ is determined from $k$ and the specific dissipation rate $\omega$, which are obtained by solving the following transport equations:
\begin{align}
    U_j \frac{\partial k}{\partial x_j} &= P_k - \beta^* k \omega
    + \frac{\partial}{\partial x_j} \left[ \left( \nu
    + \sigma_k \nu_t \right) \frac{\partial k}{\partial x_j} \right],
    \label{eq:k_transport} \\
    U_j \frac{\partial \omega}{\partial x_j} &= \frac{\gamma}{\nu_t} P_k
    - \beta_{\mathrm{SST}} \omega^2
    + \frac{\partial}{\partial x_j} \left[ \left( \nu
    + \sigma_\omega \nu_t \right) \frac{\partial \omega}{\partial x_j} \right]
    + 2(1 - F_1) \frac{\sigma_{\omega 2}}{\omega}
    \frac{\partial k}{\partial x_j} \frac{\partial \omega}{\partial x_j},
    \label{eq:omega_transport}
\end{align}
where $F_1$ is a blending function, $\beta^*$ (unrelated to the correction $\beta$ introduced in Sec.~\ref{subsubsec: Turbulence Production Correction and Input Features}) and $\sigma_{\omega 2}$ are model constants, and $\gamma$, $\beta_{\mathrm{SST}}$, $\sigma_k$, $\sigma_\omega$ are coefficients blended between inner and outer values by $F_1$. The turbulent viscosity is $\nu_t = a_1 k / \max(a_1 \omega, S F_2)$, where $a_1$ is a model constant, $S = \sqrt{2S_{ij}S_{ij}}$ is the strain rate magnitude, and $F_2$ is a blending function. The turbulence production term $P_k = \nu_t S^2$ acts as the source term for $k$ and is modified by the data-driven correction introduced in Sec.~\ref{subsubsec: Turbulence Production Correction and Input Features}. For more details on the $k$--$\omega$ SST model, please see \citet{Menter1994}.

\subsubsection{Turbulence Production Correction and Input Features}
\label{subsubsec: Turbulence Production Correction and Input Features}

To augment the $k$--$\omega$ SST model, a multiplicative correction $\beta$ is introduced to the production term $P_k$ in Eq.~\eqref{eq:k_transport}. The augmented production term is given by:
\begin{equation}
    \tilde{P}_k = P_k \left( 1 + \beta(\boldsymbol{x}) \right),
    \label{eq:augmented_Pk}
\end{equation}
where $\beta(\boldsymbol{x})$ is a spatially varying scalar correction field, with $\boldsymbol{x}$ the position vector. In the $k$-equation, Eq.~\eqref{eq:k_transport}, $P_k$ is replaced by $\tilde{P}_k$, while the $\omega$-equation, Eq.~\eqref{eq:omega_transport}, retains the baseline $P_k$. The multiplicative form ensures recovery of the baseline $k$--$\omega$ SST model when $\beta = 0$, while a non-zero $\beta$ modifies turbulence production, altering $k$ and, in turn, $\nu_t$, which affects the mean velocity field through the \ac{RST}. \citet{Schmelzer2019} showed that both a correction to the deviatoric part of the \ac{RST} and a scalar correction to the production term in the $k$-equation improved velocity predictions in separating flows, with the latter providing the larger contribution. The \ac{RST} correction is therefore not considered here, and $\beta$ constitutes the sole modeling target.

The correction $\beta$ is assumed to be a function of local mean-flow quantities. In addition, the input features must be Galilean invariant so that the resulting correction is independent of the choice of reference frame. We therefore select scalar invariants of the mean strain-rate and rotation-rate tensors as input features, following the invariant formulation of~\citet{Pope1975}. For two-dimensional flows, as considered in this study, the corresponding invariant basis reduces to two independent invariants, denoted by $I_1$ and $I_2$. The correction is therefore assumed to take the form:
\begin{equation}
    \beta = \mathcal{F}(I_1, I_2),
    \label{eq:beta_model}
\end{equation}
where $\mathcal{F}$ represents the unknown functional relationship between the input features and the correction $\beta$ that needs to be learned. Using the turbulent timescale $\tau_t = 1/(\beta^*\omega)$ for non-dimensionalization, the invariants are defined as:
\begin{equation}
    % I_1 = \tau_t^{2} S_{ij} S_{ij}, \qquad I_2 = \tau_t^{2} \varOmega_{ij} \varOmega_{ij}, \newline
    I_1 = \tau_t^{2}\, S_{ij} S_{ji}, \qquad
    I_2 = \tau_t^{2}\, \varOmega_{ij} \varOmega_{ji},
    \label{eq:I1I2}
\end{equation}
where $\varOmega_{ij} = \frac{1}{2}\left(\partial U_i/\partial x_j - \partial U_j/\partial x_i\right)$ is the mean rotation-rate tensor. Since $S_{ij}$ is symmetric and $\varOmega_{ij}$ is antisymmetric, $I_1\geq0$ and $I_2\leq0$, and their magnitudes quantify the local mean strain and rotation, respectively.

\subsection{Kolmogorov--Arnold Networks}
\label{subsec: Kolmogorov-Arnold Networks}

To approximate the unknown function $\mathcal{F}$ in Eq.~\eqref{eq:beta_model}, a \ac{KAN} is adopted to learn the mapping $(I_1,I_2)\mapsto\beta$. The \ac{KAN} provides a trainable representation of the correction that can subsequently be converted into a closed-form expression. \citet{Liu2025} demonstrated that \acp{KAN} can rediscover known physical and mathematical laws directly from data. This section introduces the theoretical foundation of \acp{KAN}, followed by their network architecture and parametrization.

\subsubsection{From Theorem to Network}
\label{subsubsec: From Theorem to Network}

The \ac{KAN} architecture is inspired by the \ac{KART}~\citep{Kolmogorov1957, Arnold1957}. The theorem states that any continuous function of $n$ variables, $f : [0,1]^n \to \mathbb{R}$, where $\mathbb{R}$ denotes the set of real numbers, can be written as a finite composition of univariate continuous functions and addition:
\begin{equation}
    f(h_1, \dots, h_n) = \sum_{j=1}^{2n+1} \varPhi_j\!\left(
    \sum_{i=1}^{n} \phi_{j,i}(h_i)\right).
    \label{eq:KAT}
\end{equation}
Here, $h_i$ ($i=1,2,\dots, n$) are the function inputs, while $\phi_{j,i} : [0,1] \to \mathbb{R}$ and $\varPhi_j : \mathbb{R} \to \mathbb{R}$ are the univariate functions. For $n = 2$, this expression can be expanded as
% \NAKD{Specialising} this expression to $n = 2$ yields:
\begin{align}
    f(h_1, h_2) &= \varPhi_1\!\left(\phi_{1,1}(h_1) + \phi_{1,2}(h_2)\right) 
    + \varPhi_2\!\left(\phi_{2,1}(h_1) + \phi_{2,2}(h_2)\right) \notag \\
    &+ \varPhi_3\!\left(\phi_{3,1}(h_1) + \phi_{3,2}(h_2)\right) 
    + \varPhi_4\!\left(\phi_{4,1}(h_1) + \phi_{4,2}(h_2)\right) \notag \\
    &+ \varPhi_5\!\left(\phi_{5,1}(h_1) + \phi_{5,2}(h_2)\right),
    \label{eq:KAT_n2_expanded}
\end{align}
\noindent which is precisely the form that \citet{Liu2025} adopt to propose the original \ac{KAN} architecture shown in Fig.~\ref{fig: KAN_structure}(left). The network consists of three layers of nodes connected by two layers of univariate functions, referred to as \textit{edge functions}. The input nodes $h_{1,1}$ and $h_{1,2}$ correspond to $h_1$ and $h_2$ in Eq.~\eqref{eq:KAT_n2_expanded}, respectively. The inner functions $\phi_{j,i}$ correspond to the first set of edge functions $\phi_{1,j,i}$, while the outer functions $\varPhi_j$ correspond to the second set $\phi_{2,1,j}$, where $i\in\{1,2\}$ and $j\in\{1,2,\ldots,5\}$. Each hidden and output node sums the outputs of its incoming edge functions, so that the network reproduces Eq.~\eqref{eq:KAT_n2_expanded}.

\subsubsection{KAN Layer and Parametrization}
\label{subsubsec: KAN Layer and Parametrization}

\begin{figure}[t]
    \centering
    \includegraphics[trim={28 0 15 0}, clip, width=0.99\textwidth]{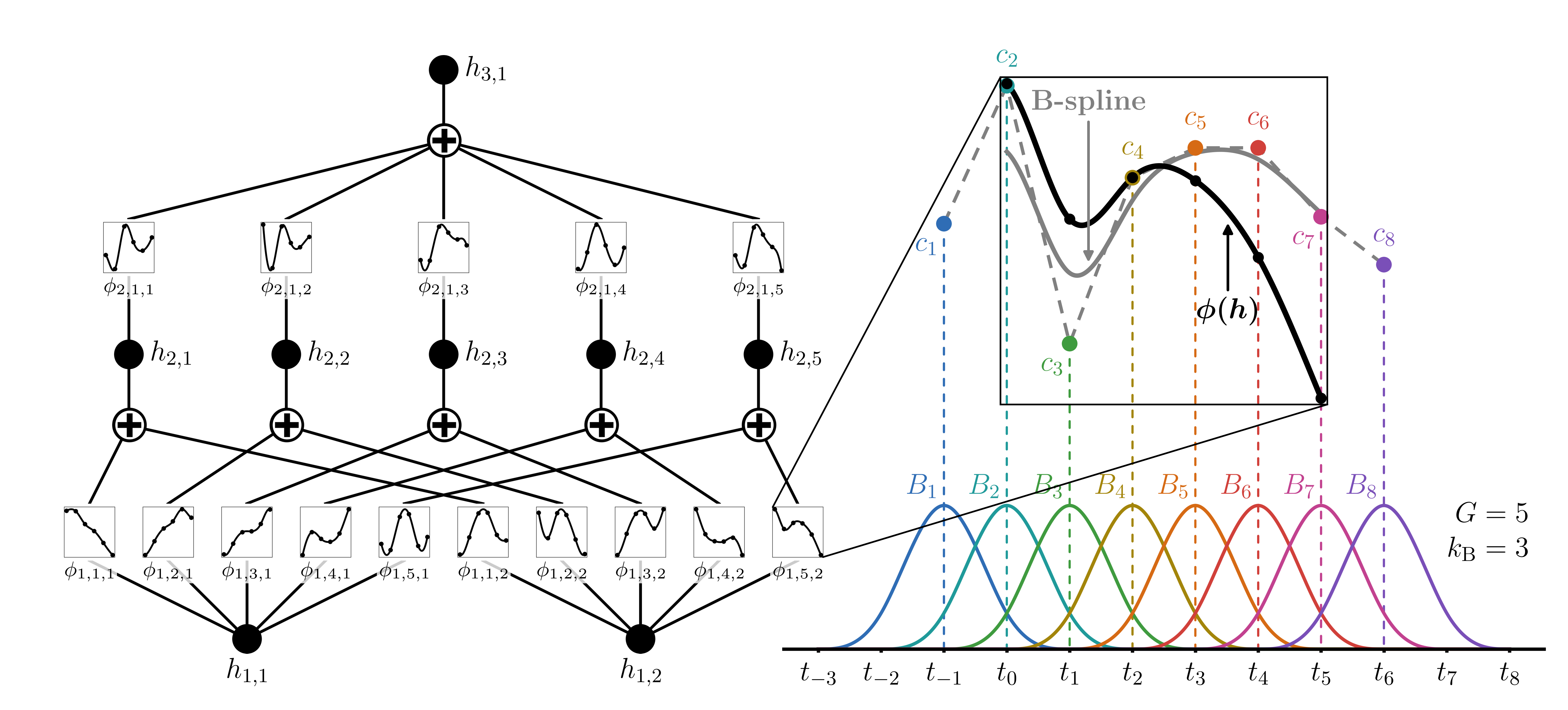}
    % \caption{Architecture of the $[2,5,1]$ \ac{KAN}, with inputs $h_{1,1}$ and $h_{1,2}$ and output $h_{3,1}$. Each edge carries a learnable edge function $\phi_{l,j,i}$ (shown as small plots on the edges), and each node sums the outputs of its incoming edges. The right panel shows a single edge function $\phi(h)$ (black), Eq.~\eqref{eq:KAN_activation}, and its B-spline term (gray), built from the basis functions $B_1,B_2,\dots,B_8$ with coefficients $c_1,c_2,\dots,c_8$ on a grid of $G=5$ intervals with spline degree $k_\mathrm{B}=3$.}
    \caption{Left: Architecture of the $[2,5,1]$ \ac{KAN}, with inputs $h_{1,1}$ and $h_{1,2}$ and output $h_{3,1}$. Right: A single edge function $\phi(h)$ (black) and its B-spline term (gray solid line), constructed from the basis functions $B_1, B_2, \dots, B_8$ with coefficients $c_1, c_2, \dots, c_8$ on a grid of $G = 5$ intervals with spline degree $k_{\mathrm{B}} = 3$. The gray dashed line connects the coefficients, and the colored dashed lines link each coefficient to its basis function.}
    \label{fig: KAN_structure}
\end{figure}

Having represented Eq.~\eqref{eq:KAT_n2_expanded} as the network in Fig.~\ref{fig: KAN_structure}(left), a more general \ac{KAN} architecture can be defined by introducing the concept of a \textit{\ac{KAN} layer}. Generalizing the notation (depicted in Fig.~\ref{fig: KAN_structure}), the node values and edge functions are denoted by $h_{l,i}$ and $\phi_{l,j,i}$, respectively, where $l$ denotes the layer index, $i$ the source node, and $j$ the destination node. A \ac{KAN} layer connects two adjacent layers of nodes through a single layer of edge functions. For a \ac{KAN} layer with $n_l$ input nodes and $n_{l+1}$ output nodes, the value at node $j$ of layer $l+1$ is given by:
\begin{equation}
    h_{l+1,j} = \sum_{i=1}^{n_l} \phi_{l,j,i}\!\left(h_{l,i}\right), \quad j = 1, \dots, n_{l+1}.
    \label{eq:KAN_layer}
\end{equation}
The number of \ac{KAN} layers and the number of nodes in each layer can be varied to adjust the model capacity, similar to \acp{NN}. Following \citet{Liu2025}, a general \ac{KAN} consisting of $L$ \ac{KAN} layers is specified by its shape $[n_1,n_2,\dots,n_{L+1}]$, where $n_l$ denotes the number of nodes in node layer $l$ ($l=1,\dots,L+1$). For example, the network in Fig.~\ref{fig: KAN_structure}(left) has the shape $[2,5,1]$.

% KAN layer into trainable 
Having defined the \ac{KAN} layer, we next consider the parametrization of each edge function $\phi_{l,j,i}$. Each edge function uses the same functional form:
\begin{equation}
\phi_{l,j,i}(h_{l,i})
=
w_s \underbrace{\sum_{r=1}^{G+k_\mathrm{B}} c_r B_r(h_{l,i})}_{\text{B-spline}}
+
w_b \underbrace{\frac{h_{l,i}}{1+e^{-h_{l,i}}}}_{\text{SiLU}},
\label{eq:KAN_activation}
\end{equation}
where $B_r(h_{l,i})$ denotes the B-spline basis function, $c_r$ its corresponding coefficient, and $w_s$ and $w_b$ are scalars controlling the contributions of the B-spline and \ac{SiLU} terms, respectively. Figure~\ref{fig: KAN_structure}(right) illustrates the resulting edge function $\phi$ (black) and its B-spline contribution (gray), with the former combining the B-spline and \ac{SiLU} terms. The parameters $c_r$, $w_s$, and $w_b$ are optimized during training. The \ac{SiLU} term acts as a residual activation function to improve optimizability, while the spline coefficients $c_r$ are initialized to small values such that the spline contribution is close to zero at the start of training.

The B-spline is defined over a grid spanning the range of its input values. For a grid with $G$ intervals, $G+1$ grid points are placed within this range. For a spline of degree $k_\mathrm{B}$, $k_\mathrm{B}$ additional grid points are introduced on each side, giving a total of $G+1+2k_\mathrm{B}$ grid points and $G+k_\mathrm{B}$ B-spline basis functions. For example, choosing $G=5$ and $k_\mathrm{B}=3$ gives 12 grid points ($t_{-3},t_{-2},\dots,t_8$) and 8 cubic B-spline basis functions ($B_1,B_2,\dots,B_8$), as shown in Fig.~\ref{fig: KAN_structure}(right). Together with the two scaling coefficients $w_s$ and $w_b$, each edge function thus has 10 trainable parameters. In addition, the grid locations of each spline can be updated during training based on incoming samples, allowing the spacing to vary between uniform and sample-adaptive configurations. In this work, uniform grid spacing is used, as it distributes the spline coefficients $c_r$ evenly across the input range, with the aim of promoting generalization. During inference, input values outside the interior grid range are not clipped. Within the $k_\mathrm{B}$ extended intervals on each side, the B-spline contribution fades smoothly to zero, beyond which only the \ac{SiLU} term remains.

\subsection{Three-Stage Symbolic Model Discovery Framework}
\label{subsec: Three-Stage Symbolic Model Discovery Framework}

To obtain a closed-form expression for the unknown function $\mathcal{F}$ in Eq.~\eqref{eq:beta_model}, we propose a three-stage framework, as outlined in the Introduction (Sec.~\ref{sec: Introduction}), that separates \textit{a posteriori} training from model compression and symbolic extraction. This separation is motivated by three considerations. First, adjoint-based optimization requires continuous model parameters for which gradients can be computed, whereas pruning during model compression and function selection during symbolic extraction involve discrete, non-differentiable operations. Second, performing \textit{a posteriori} training without regularization or prescribed symbolic operators allows the \ac{KAN} to focus solely on improving flow predictions without restricting its representational capacity. Third, separating the stages enables regularization parameters to be tuned outside the computationally expensive \textit{a posteriori} training phase. In this way, model compression and symbolic extraction can be performed efficiently in an \textit{a priori} setting, aiming to simplify the trained \ac{KAN} while preserving the learned mapping. The methodology of each stage is described in the following subsections.

\subsubsection{Stage~I: A Posteriori Adjoint Training of KAN}
\label{subsec: Stage 1}

In this stage, the \ac{KAN} is trained \textit{a posteriori} within the \ac{CFD} loop to predict the correction from the prescribed input features. The primary aim is to obtain the \ac{KAN} model of a given complexity that maps the specified input features $(I_1, I_2)$ to a correction $\hat{\beta}$ whose resulting flow prediction best matches the reference velocity data. Here, the hat distinguishes the \ac{KAN} output from the general correction $\beta$ in Eq.~\eqref{eq:augmented_Pk}. Thus, no sparsity or complexity penalty is imposed at this stage, and the network is treated as a black-box data-driven model.

\begin{figure}[b]
    \centering     
    \includegraphics[trim=0cm 0cm 0cm 0cm, clip=true, width=0.70\textwidth] {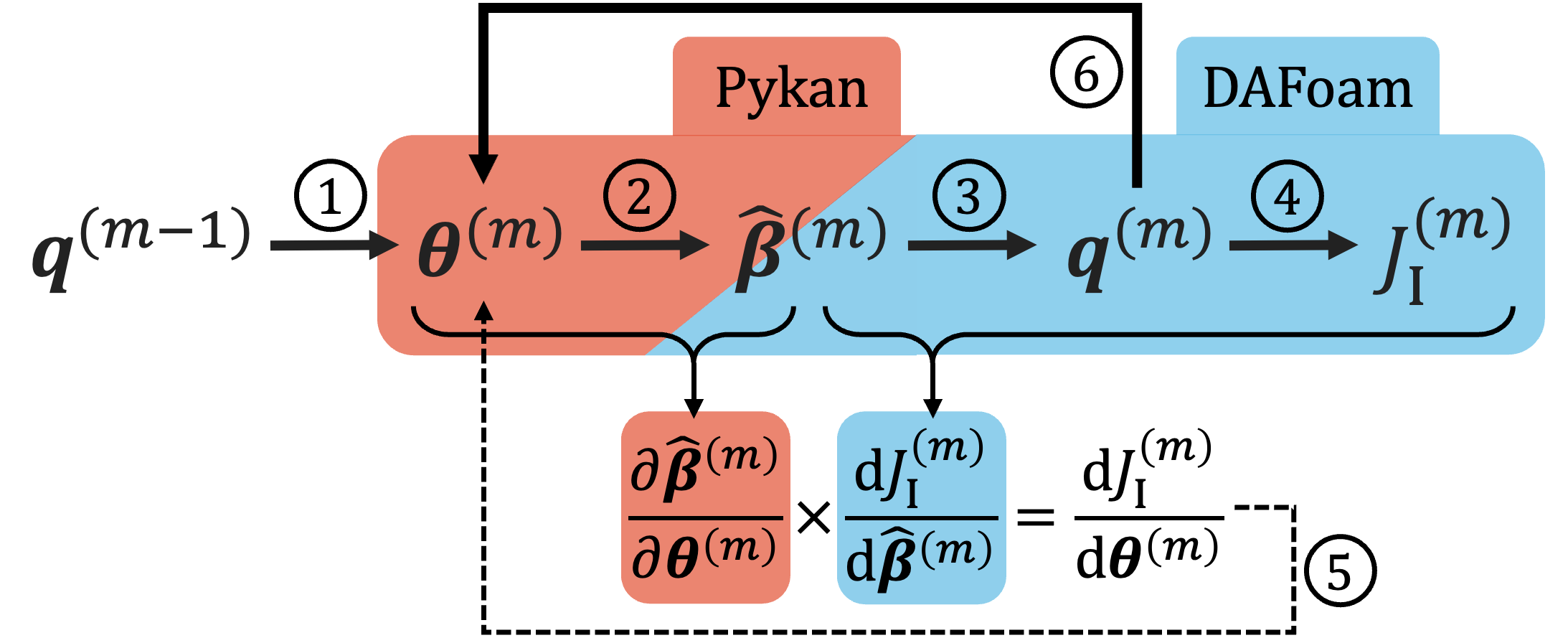}
    \caption{Adjoint-based \textit{a posteriori} training of the \ac{KAN} (Stage~I). The circled numbers correspond to the steps of one training iteration, described in the text.}   
    \label{fig: DAKAN}
\end{figure}

In this study, a $[2,5,1]$ \ac{KAN} is adopted, corresponding to the $n=2$ \ac{KART} representation and following the notation introduced in Sec.~\ref{subsubsec: KAN Layer and Parametrization}. The network is implemented using the PyTorch-based \texttt{pykan} library~\citep{Liu2025}. The two inputs are the invariants $(I_1,I_2)$ defined in Eq.~\eqref{eq:I1I2}, and the single output is the correction $\hat{\beta}$, i.e. $h_{1,1}=I_1$, $h_{1,2}=I_2$, and $h_{3,1}=\hat{\beta}$ in Fig.~\ref{fig: KAN_structure}(left). Each edge function uses a B-spline with $k_\mathrm{B}=3$ and $G=5$ grid intervals. Since the $[2,5,1]$ architecture contains 15 edge functions, the network has 150 trainable parameters in total. During training, the grid spacing of each edge function is kept uniform, while the interior grid range is adjusted to the corresponding input samples. The grid is fixed after training.

With the network architecture specified, we next describe how the \ac{KAN} parameters are updated through adjoint-based optimization. The primal and discrete adjoint solves are performed using the \texttt{DASimpleFoam} solver from \ac{DAFoam}~\citep{He2018,He2020}, an OpenFOAM-based discrete adjoint framework. The training procedure is illustrated in Fig.~\ref{fig: DAKAN}, with the circled numbers corresponding to the steps below. Each training iteration proceeds as follows.

\begin{enumerate}
% [label=(\arabic*)]
\renewcommand{\labelenumi}{(\arabic{enumi})}

\item \textbf{Compute the input features.} Starting from the previous flow state $\boldsymbol{q}^{(m-1)}$ (for the first iteration, this is the initial flow state $\boldsymbol{q}^{(0)}$), the flow invariants $(I_1^{(m-1)},I_2^{(m-1)})$ are computed and passed to the \ac{KAN}. Bold symbols denote vectors over all model parameters ($\boldsymbol{\theta}$) or over all $N_{\mathrm{cells}}$ mesh cells ($\boldsymbol{q}$, $\hat{\boldsymbol{\beta}}$), with $N_{\mathrm{cells}}$ the number of cells. 

\item \textbf{Predict the correction.} Using the current parameters $\boldsymbol{\theta}^{(m)}$, the \ac{KAN} forward pass predicts the correction field $\hat{\boldsymbol{\beta}}^{(m)}$.

\item \textbf{Solve the corrected flow.} The predicted correction field $\hat{\boldsymbol{\beta}}^{(m)}$ is passed to the forward \ac{RANS} solver, which performs the primal solve and obtains the current flow state $\boldsymbol{q}^{(m)}$.
% \ac{DAFoam} solver

\item \textbf{Evaluate the objective.} Using $\boldsymbol{q}^{(m)}$, the Stage~I objective $J_{\mathrm{I}}^{(m)}$ is evaluated against the \ac{DNS} reference as
\begin{equation}
    J_{\mathrm{I}} = \frac{1}{2 N_{\mathrm{cells}}} \left[
        \sum_{c=1}^{N_{\mathrm{cells}}} \left(U_{x,c} - U_{x,c}^{\mathrm{DNS}}\right)^2
        + \sum_{c=1}^{N_{\mathrm{cells}}} \left(U_{y,c} - U_{y,c}^{\mathrm{DNS}}\right)^2
    \right],
    \label{eq:stage1_obj}
\end{equation}
where $U_{x,c}$ and $U_{y,c}$ are the streamwise and vertical velocity components at cell $c$, respectively, and the superscript $\mathrm{DNS}$ denotes the corresponding reference values from the \ac{DNS} data.

\item \textbf{Compute the gradient and update the \ac{KAN}.} Using the current flow solution and objective, the discrete adjoint in \ac{DAFoam} provides $\mathrm{d}J_{\mathrm{I}}^{(m)}/\mathrm{d}\hat{\boldsymbol{\beta}}^{(m)}$ through an additional linear solve. Automatic differentiation through the \ac{KAN} using \texttt{pykan} provides $\partial\hat{\boldsymbol{\beta}}^{(m)}/\partial\boldsymbol{\theta}^{(m)}$. These derivatives are combined through the chain rule:
% in PyTorch; in \ac{DAFoam}
\begin{equation}
    \frac{\mathrm{d}J_{\mathrm{I}}^{(m)}}{\mathrm{d}\boldsymbol{\theta}^{(m)}}
    =
    \frac{\mathrm{d}J_{\mathrm{I}}^{(m)}}{\mathrm{d}\hat{\boldsymbol{\beta}}^{(m)}}\,
    \frac{\partial\hat{\boldsymbol{\beta}}^{(m)}}{\partial\boldsymbol{\theta}^{(m)}}.
    \label{eq:chain_KAN}
\end{equation}
The resulting gradient is passed to the optimizer, which updates the \ac{KAN} parameters from $\boldsymbol{\theta}^{(m)}$ to $\boldsymbol{\theta}^{(m+1)}$ to reduce $J_{\mathrm{I}}$.

\item \textbf{Proceed to the next iteration.} The current flow state $\boldsymbol{q}^{(m)}$ becomes the previous flow state for iteration $m+1$, and the procedure is repeated using $\boldsymbol{\theta}^{(m+1)}$.

\end{enumerate}

The Stage~I objective $J_{\mathrm{I}}$ defined in Eq.~\eqref{eq:stage1_obj} represents the mean squared error of the velocity against the \ac{DNS} reference, averaged over all mesh cells. Since the \ac{RANS} solution is two-dimensional, only the streamwise and vertical velocity components are considered. The sum runs over both components at all $N_{\mathrm{cells}}$ cells, so $J_{\mathrm{I}}$ is normalized by the total number of terms, $2N_{\mathrm{cells}}$. Each cell is weighted equally, rather than by its volume, so regions with finer mesh resolution, particularly near the walls where the baseline errors are concentrated, contribute more strongly to the objective. No regularization is applied in this stage, so the optimization focuses solely on reducing $J_{\mathrm{I}}$ within the $[2,5,1]$ architecture. In addition, for the parameter update in step~(5), the \ac{KAN} parameters are optimized using L-BFGS, following the original \ac{KAN} implementation~\citep{Liu2025}.

The result of Stage~I is a \ac{KAN} trained \textit{a posteriori} that represents $\hat{\beta}$ as a function of $(I_1,I_2)$. In addition to providing the correction model, the trained \ac{KAN} generates an input-output dataset $(I_1,I_2,\hat{\beta})^{\mathrm{I}}$, where the superscript $\mathrm{I}$ denotes Stage~I. This dataset is subsequently used in Stage~II to compress the network while aiming to preserve the learned mapping.

\subsubsection{Stage~II: A Priori Compression and Pruning }
\label{subsec: Stage 2}

% why we need Stage~II
If the \ac{KAN} obtained in Stage~I is larger than necessary, Stage~II aims to reduce its complexity while preserving the learned mapping. Since no sparsity constraint is imposed in Stage~I, the trained network may contain more active edge functions than necessary, making the overall mapping difficult to interpret even though individual edge functions can be inspected. Direct symbolic replacement could therefore produce an unnecessarily complex closed-form expression. Stage~II compresses the network, preparing the model for symbolic extraction in Stage~III.

% How Stage~II is achieved
For this purpose, the selected Stage~I \ac{KAN} is transferred to a separate \textit{a priori} training procedure together with $(I_1,I_2,\hat{\beta})^{\mathrm{I}}$. The \ac{CFD} solver is no longer involved, and the network is retrained in an \textit{a priori} manner on this dataset. Since the dataset is generated in Stage~I by the selected \ac{KAN}, $\hat{\beta}$ is by construction predictable from the corresponding inputs $(I_1,I_2)$, and the dataset retains the effect of the coupled \textit{a posteriori} training. To compress the network while preserving this mapping, sparsity-promoting regularization is introduced during retraining. The resulting network is then pruned to remove inactive parts, after which the reduced model is retrained.

% Compression steps
The compression consists of three steps, following the procedure in \citet{Liu2025}. First, the Stage~I model is retrained with sparsity-promoting regularization. Second, inactive nodes and edges are pruned. Finally, the pruned network is retrained without regularization to recover any accuracy lost during pruning.

% Step 1 -regularization
For the first step, the Stage~II objective combines a squared-error data-fit term with $L_1$ and entropy regularization:
\begin{equation}
J_{\mathrm{II}} =
  \frac{1}{N_{\mathrm{cells}}}\underbrace{
  \sum_{c=1}^{N_{\mathrm{cells}}}
  \left(
  \hat{\beta}_c-\hat{\beta}_c^{\mathrm{I}}
  \right)^2
  }_{\text{data fit}}
  +
  \underbrace{
  \lambda_{\mathrm{L1}}
  \sum_{l=1}^{L}\lvert E_l\rvert_1
  +
  \lambda_{\mathrm{ent}}
  \sum_{l=1}^{L}\mathrm{Ent}(E_l)
  }_{\text{regularization}},
\label{eq:KAN_reg}
\end{equation}
where $\hat{\beta}_c$ is the current Stage~II prediction at cell $c$, $\hat{\beta}_c^{\mathrm{I}}$ is the corresponding target from Stage~I, and $L$ is the number of \ac{KAN} layers. The quantities $\lvert E_l\rvert_1$ and $\mathrm{Ent}(E_l)$ denote the $L_1$ and entropy regularization terms of layer $l$, respectively, while $\lambda_{\mathrm{L1}}$ and $\lambda_{\mathrm{ent}}$ are their corresponding weights. Both regularization terms are constructed from scalar importance measures assigned to the individual edge functions. The data-fit term preserves the mapping obtained in Stage~I, while the regularization terms promote a sparse network structure.

% scalar importance
To define the regularization terms, each edge function $\phi_{l,j,i}$ is assigned a scalar importance:
\begin{equation}
s_{l,j,i}
=
\frac{
\mathrm{std}\!\left(
\phi_{l,j,i}(\boldsymbol{h}_{l,i})
\right)
}{
\mathrm{std}\!\left(\boldsymbol{h}_{l,i}\right)+\epsilon
},
\qquad
\epsilon=0.1,
\label{eq:edge_importance}
\end{equation}
where $\boldsymbol{h}_{l,i}\in\mathbb{R}^{N_{\mathrm{cells}}}$ contains the $N_{\mathrm{cells}}$ input values passed from node $i$ in layer $l$ to the edge function $\phi_{l,j,i}$, and the standard deviation is evaluated over these samples. The importance $s_{l,j,i}$ measures the variation of the edge output relative to that of its input and approaches zero for an inactive edge.

% L1 reg
The $L_1$ regularization term is defined as the sum of the edge importances within each layer:
\begin{equation}
\lvert E_l\rvert_1
=
\sum_{i=1}^{n_l}
\sum_{j=1}^{n_{l+1}}
s_{l,j,i},
\label{eq:l1}
\end{equation}
where $n_l$ and $n_{l+1}$ are the numbers of nodes in the two adjacent layers. Minimizing this term reduces the overall importance of unnecessary edges.

The entropy regularization controls how the edge importance is distributed across the network. For each edge, the importance is normalized with respect to the edges connected to the same input and output nodes:
\begin{equation}
\tilde{s}^{\,\mathrm{in}}_{l,j,i}
=
\frac{
s_{l,j,i}
}{
\sum_{j'=1}^{n_{l+1}}s_{l,j',i}+1
},
\qquad
\tilde{s}^{\,\mathrm{out}}_{l,j,i}
=
\frac{
s_{l,j,i}
}{
\sum_{i'=1}^{n_l}s_{l,j,i'}+1
},
\label{eq:r_norm}
\end{equation}
and the layer entropy is given by
\begin{equation}
\mathrm{Ent}(E_l)
=
-\frac{1}{n_{l+1}}\sum_{j=1}^{n_{l+1}}
\sum_{i=1}^{n_l}
\tilde{s}^{\,\mathrm{out}}_{l,j,i}
\log_2 \tilde{s}^{\,\mathrm{out}}_{l,j,i}
-
\frac{1}{n_{l}}\sum_{i=1}^{n_l}
\sum_{j=1}^{n_{l+1}}
\tilde{s}^{\,\mathrm{in}}_{l,j,i}
\log_2 \tilde{s}^{\,\mathrm{in}}_{l,j,i}.
\label{eq:entropy}
\end{equation}
A lower entropy corresponds to the edge importance being concentrated on a smaller subset of connections. 

The two regularization terms therefore play complementary roles. The $L_1$ term reduces the overall edge importance, while the entropy term encourages the remaining importance to be concentrated on fewer edges.

For Stage~II, we set $\lambda_{\mathrm{L1}}=\lambda_{\mathrm{ent}}=10^{-4}$. The network is optimized using L-BFGS with a learning rate of $0.1$, a history size of $10$, and a strong Wolfe line search. All other \ac{KAN} settings are inherited from Stage~I.

After the regularized training, the network is pruned to remove inactive components. For this, each edge is assigned an attribution score that measures its contribution to the network output, and each node is assigned the sum of the scores of its outgoing edges~\citep{Liu2025}. Nodes with a score below $10^{-2}$ are removed, reducing the network width, and the remaining edges with a score below $3\times10^{-2}$ are masked. The pruned network is then retrained on the same $(I_1,I_2,\hat{\beta})^{\mathrm{I}}$ dataset with the regularization disabled, allowing the retained edge functions to recover any accuracy lost during pruning.

The result of Stage~II is a compact \ac{KAN} that preserves the mapping obtained in Stage~I while retaining only the dominant edge functions. This compressed model is carried forward to Stage~III, where the remaining edge functions are replaced by symbolic expressions.

\subsubsection{Stage~III: Symbolic Extraction}
\label{subsec:stage3}

% why and how Stage~III
In Stage~III, a closed-form expression for $\hat{\beta}(I_1,I_2)$ is obtained, which can be implemented in any \ac{CFD} solver without any \ac{ML} library. Following \citet{Liu2025}, each edge function of the compact \ac{KAN} from Stage~II is approximated by a candidate univariate function $f$ from a symbolic library in the affine form
\begin{equation}
    \phi(\xi) \approx c\,f(a\xi+b)+d,
    \label{eq:affine_fit}
\end{equation}
where $\xi$ denotes a generic scalar input and $(a,b,c,d)$ are fitted parameters. Each edge function is replaced by the selected candidate, after which the coefficients of the fitted functions are retrained.

% symbolic library
The symbolic library $\mathcal{L}=\mathcal{L}_{\mathrm{orig}}\cup\mathcal{L}_{\mathrm{add}}$ contains 46 candidate functions. The 27 original functions are
\begin{equation}
\begin{aligned}
\mathcal{L}_{\mathrm{orig}} = \Big\{\,
& \xi^{\pm m}\ (m=1,\dots,5),\ \ \sqrt{\xi},\ \ \frac{1}{\sqrt{\xi}}, \ \ \xi^{1.5}, \\
& e^{\xi},\ \ \ln \xi,\ \ |\xi|,\ \ \mathrm{sgn}(\xi),\ \ e^{-\xi^2},\ \ 0, \\
& \sin \xi,\ \ \cos \xi,\ \ \tan \xi,\ \ \tanh \xi, \\ 
&\arcsin \xi,\ \ \arccos \xi,\ \ \arctan \xi,\ \ \mathrm{arctanh}\, \xi
\,\Big\},
\end{aligned}
\label{eq:sym_lib_std}
\end{equation}
and an additional 19 functions are introduced in this work:
\begin{equation}
\begin{aligned}
\mathcal{L}_{\mathrm{add}} = \Big\{\,
& \xi(1+\xi^2),\ \ \xi(1+\xi^4), \ \ e^{\xi}-1,\ \ 1-e^{-\xi},\\
& \tanh^2 \xi,\ \ \tanh^4 \xi, \ \ \ln(1+\xi),\ \ \ln(1+e^{\xi}),\\
& \mathrm{sgn}(\xi)|\xi|^{m+0.5}\ (m=0,1,2), \ \ \mathrm{sgn}(\xi)\ln(1+|\xi|) ,\\
& \frac{\xi}{\xi+1},\ \ \frac{\xi}{\xi^2+1},\ \ \frac{\xi}{|\xi|+1},\ \ \frac{1}{\sqrt{\xi^2+1}}, \ \ \frac{\xi^m}{\xi^m+1}\ (m=2,3,4) \,\Big\}.
\end{aligned}
\label{eq:sym_lib}
\end{equation}
Some of the added functions are motivated by the modeling guidelines of \citet{Spalart2023}, such as the Hill function $\xi^3/(\xi^3+1)$, which recovers the $f_{v1}$ function of the Spalart--Allmaras model \citep{Spalart1992}, and sign-preserving functions, following the recommendation to retain the sign of turbulence inputs rather than discarding it through the absolute value.

% fitting
Each retained edge function $\phi_{l,j,i}$ is fitted independently with every candidate $f\in\mathcal{L}$ in the affine form of Eq.~\eqref{eq:affine_fit}, where the fitting target is the complete edge function including the \ac{SiLU} term. The fitting data of each edge function are its input--output pairs, recorded as the $(I_1,I_2,\hat{\beta})^{\mathrm{I}}$ dataset passes through the compact \ac{KAN} obtained in Stage~II. The inner parameters $(a,b)$ are found by a grid search that maximizes the coefficient of determination $R^2$ between $f(a\xi+b)$ and $\phi_{l,j,i}(\xi)$, starting from a uniform $101\times101$ grid over $a,b\in[-10,10]$ that is refined twice around the best point. The outer parameters $(c,d)$ are then obtained by linear least squares.

For each edge, the candidates are ranked using the default criterion, which combines $R^2$ with a penalty on function complexity, assigned a score from 0 to 5 (e.g., 1 for $\xi$, 2 for $\sin\xi$, and 4 for $\arcsin\xi$). In this work, however, the final selection is made manually from the ten highest-ranked candidates, considering the individual fit accuracy ($R^2$), function behavior, and accuracy of the resulting symbolic model after joint optimization.

% fine-tuning and closed form
Since the edges are fitted independently, the fitting errors compound through the network. The symbolic network is therefore retrained on the $(I_1,I_2,\hat{\beta})^{\mathrm{I}}$ dataset, updating the affine parameters $(a,b,c,d)$ of all edges simultaneously (joint training) using L-BFGS with the settings of Stage~II and the objective in Eq.~\eqref{eq:KAN_reg} without its regularization terms. In this work, the offset $d$ of the output edge is fixed to zero, so that $\hat{\beta}$ contains no constant term independent of $(I_1,I_2)$.

The result of Stage~III is a closed-form expression for $\hat{\beta}(I_1,I_2)$. In the \ac{RANS} simulations, it replaces the \ac{KAN} and is evaluated directly as an algebraic expression.
% as a plain NumPy expression

\subsection{Periodic Hill Flow and RANS Simulations}\label{subsec: RANS and DNS}

The proposed framework is demonstrated on the two-dimensional parameterized periodic hill flow, a common benchmark for turbulence modeling due to its separation and recirculation region, which are challenging to predict accurately with \ac{RANS} models. The parameterized dataset provides reference \ac{DNS} data across different hill geometries, enabling systematic training and testing of the proposed models~\citep{Xiao2020, Laizet2021}. The flow cases and reference \ac{DNS} data used for training and evaluation are introduced first, followed by the \ac{RANS} setup and the types of simulations conducted in this study.

\subsubsection{Flow Cases and Reference DNS Data}
\label{subsubsec: Periodic Hill}

\begin{figure}[t]
    \centering
    \includegraphics[trim=0cm 0cm 0cm 0cm, clip=true, width=0.8\textwidth]{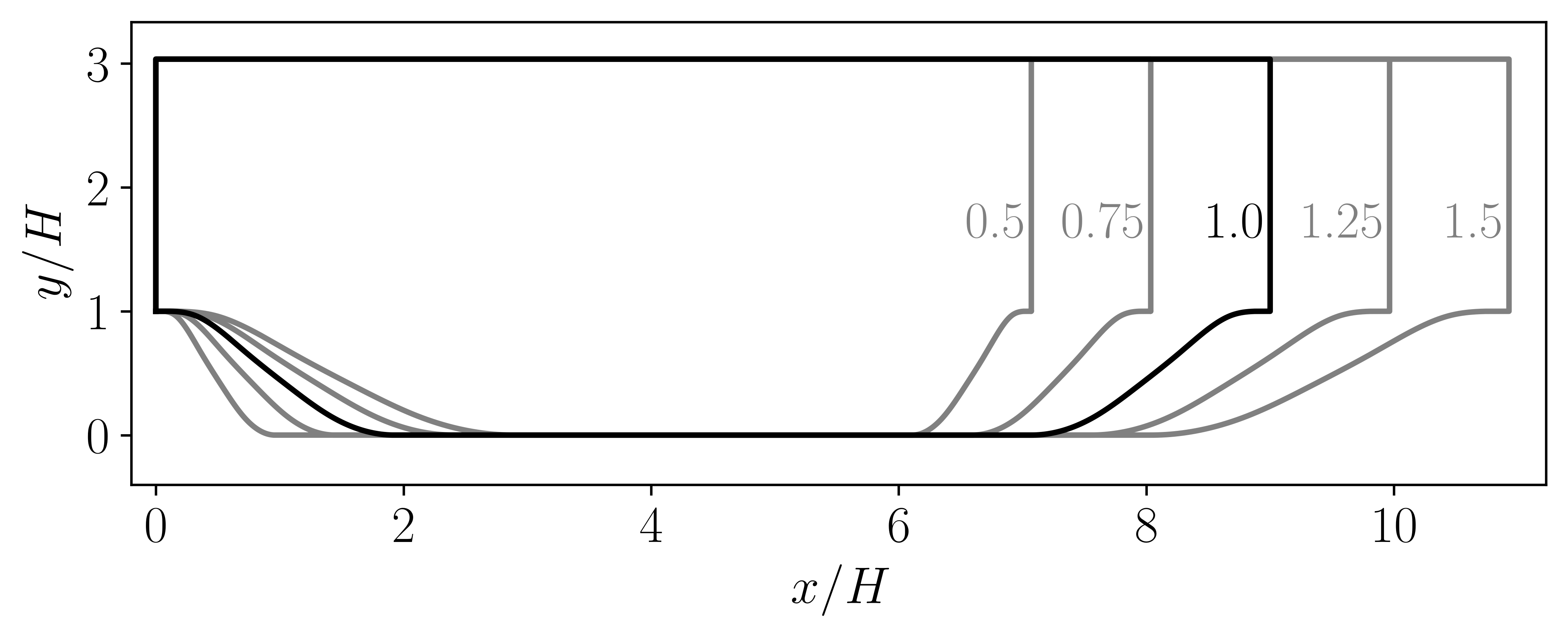}
    \caption{Periodic hill geometries for different shape factors $\alpha$~\citep{Xiao2020}.}
    \label{fig: ph_shapes}
\end{figure}

% cases
Five periodic hill geometries are considered, taken from the periodic hill \ac{DNS} database of \citet{Xiao2020}, extended by \citet{Laizet2021} to 29 simulations with different hill shapes, domain lengths, and domain heights. The five geometries differ in the shape factor $\alpha$, which scales the width of the hill while keeping its height $H$ constant, with $\alpha \in \{0.5,\,0.75,\,1.0,\,1.25,\,1.5\}$, as shown in Fig.~\ref{fig: ph_shapes}. As $\alpha$ decreases, the hill becomes steeper, whereas increasing $\alpha$ produces gentler slopes.

% domain and flow conditions
All five geometries have the vertical domain height $L_y/H = 3.036$ and the streamwise domain length $L_x/H = 3.858\,\alpha + 5.142$, so that $\alpha=1.0$ corresponds to the standard periodic hill with $L_x/H=9$. All cases are at $Re = U_b H/\nu = 5600$, based on the hill height $H$ and the bulk velocity $U_b$ at the hill crest.

% train/test split
The data-driven models are trained on $\alpha=1.0$ only and evaluated on all five geometries. The evaluation on $\alpha=1.0$ assesses the performance on the training case, while the four unseen geometries, with two steeper ($\alpha=0.5,\,0.75$) and two gentler ($\alpha=1.25,\,1.5$) hills, assess the generalizability of the models to different hill shapes.

% DNS
\citet{Laizet2021} performed the three-dimensional \ac{DNS} with the high-order finite-difference solver Incompact3d~\citep{Laizet2009}, where the hill geometry is represented by an immersed boundary method on a Cartesian mesh. From these, the database provides two-dimensional fields in the streamwise--vertical ($x$--$y$) plane, averaged in time and in the spanwise direction, including the mean velocity and pressure, the \ac{RST}, and the mean dissipation \citep{Laizet2021}.
% The solver setup was validated against the benchmark data of \citet{Breuer2009} in \citet{Xiao2020}. 

In this work, these fields are interpolated onto the two-dimensional \ac{RANS} meshes. The interpolated fields serve as the reference for both training, through the velocity $\boldsymbol{U}^{\mathrm{DNS}}$ in the objective $J_\mathrm{I}$ in Eq.~\eqref{eq:stage1_obj}, and the evaluation of all models on the five geometries.

\subsubsection{RANS Setup}
\label{subsubsec: RANS Setup}

% physical modeling
The two-dimensional \ac{RANS} simulations are performed with the $k$--$\omega$ \ac{SST} model. Periodic boundary conditions are applied in the streamwise direction and no-slip conditions at the lower and upper walls. At the walls, $k=0$ and $\nu_t=0$ are imposed, and $\omega$ is set by the blended wall function of OpenFOAM.

% physical modeling 2
The flow is driven by a uniform streamwise body force $f^{\mathrm{body}}$ in Eq.~\eqref{eq:RANS_momentum}, which is applied in two different ways. During training, $f^{\mathrm{body}}$ is fixed to the value obtained from the \ac{DNS} mean fields on their original Cartesian mesh, computed from the volume-averaged streamwise momentum balance and verified against the total drag on the lower and upper walls. With the driving force matched to the \ac{DNS}, any velocity discrepancy against the \ac{DNS} is attributable to the turbulence closure, which is the error the correction $\beta$ targets. For the evaluation of the trained models, $f^{\mathrm{body}}$ is instead adjusted at every iteration to maintain a fixed volume-averaged streamwise velocity. This velocity is set such that the bulk velocity $U_b$ at the hill crest gives $Re \approx 5600$. In this setting, $f^{\mathrm{body}}$ corresponds to the total drag on the lower and upper walls and serves as an additional quantity for assessing the models.

% numerical setup
The trained models are evaluated using the \texttt{simpleFoam} solver of OpenFOAM. The meshes of the five geometries are taken from \citet{McConkey2026}, each with $120\times130$ cells. In all \ac{RANS} simulations, the first-cell $y^+$ at the wall does not exceed $1.6$, and its mean does not exceed $0.8$. The near-wall region is therefore resolved, and the $\omega$ wall function reduces to its viscous-sublayer value. All terms are discretized with second-order schemes, except for the convection of $k$ and $\omega$, which uses a first-order upwind scheme.

\subsubsection{RANS Simulation Types}
\label{subsubsec: Simulation Cases}

% compared models
The models compared are summarized in Table~\ref{tab: sim_cases}. The baseline $k$--$\omega$ SST model corresponds to $\beta=0$. In field inversion, $\beta$ is treated as an independent value in each cell and optimized using the discrete adjoint method with the \ac{IPOPT} to minimize the objective $J_\mathrm{I}$ in Eq.~\eqref{eq:stage1_obj}, without any dependence on the input features. Since it is obtained separately for each geometry, it serves as a case-specific reference for the accuracy achievable by models of the form in Eq.~\eqref{eq:beta_model}. The \textit{large-KAN}, \textit{small-KAN}, and \textit{symbolic} models are obtained from Stages~I, II, and III, respectively. For comparison, an \ac{NN} with two hidden layers of 16 neurons and \ac{ReLU} activation (337 trainable parameters) is trained with the same adjoint-based procedure as the large-KAN in Stage~I. 
% Since it is obtained separately for each geometry, it serves as a case-specific upper bound for models of the form in Eq.~\eqref{eq:beta_model}. 

\begin{table}[t]
    \centering
    \caption{\ac{RANS} simulation cases compared in this work.}
    \label{tab: sim_cases}
    % \setlength{\tabcolsep}{12pt}
    % \begin{tabular}{l l l l}
    \begin{ruledtabular}
    \begin{tabular*}{\linewidth}{@{\extracolsep{\fill}} l l l l @{}}
    % \hline
    Model & Correction $\beta$ & Obtained by & Trained on \\
    \hline
    Baseline & $0$ & -- & -- \\
    Field inversion & value per cell & adjoint optimization & each geometry \\
    Large-KAN & $\mathrm{KAN}$ & Stage~I (Sec.~\ref{subsec: Stage 1}) & $\alpha=1.0$ \\
    Small-KAN & $\mathrm{KAN}$ & Stage~II (Sec.~\ref{subsec: Stage 2}) & $\alpha=1.0$ \\
    Symbolic & closed form & Stage~III (Sec.~\ref{subsec:stage3}) & $\alpha=1.0$ \\
    NN & $\mathrm{NN}$ & as in Stage~I & $\alpha=1.0$ \\
    % \hline
    \end{tabular*}
    \end{ruledtabular}
    % \end{tabular}
\end{table}

\section{Results and Discussion}\label{sec: Results}

This section presents the results of the three-stage framework (Sec.~\ref{subsec: Three-Stage Symbolic Model Discovery Framework}) applied to the periodic hill flow, organized as four questions that build on one another. Section~\ref{sec:aposteriori_training} examines whether the \ac{KAN} can be trained \textit{a posteriori} through the discrete adjoint. Here the \ac{KAN} is used as a black-box model and compared with a conventional \ac{NN} trained with the same procedure. Section~\ref{sec:compression} examines whether the trained \ac{KAN} can be compressed and converted into a closed-form expression while retaining its learned mapping. Section~\ref{sec:training_case} evaluates all models on the training geometry $\alpha = 1.0$ against the \ac{DNS} and field inversion. Although the models give similar flow predictions, their correction fields differ substantially, which highlights the non-uniqueness of the inverse problem. Finally, Sec.~\ref{sec:generalizability} assesses how the models trained on $\alpha = 1.0$ transfer to the four unseen hill geometries. The \ac{RANS} simulation cases compared throughout this section are summarized in Table~\ref{tab: sim_cases}.
% and its consequences for learning a correction from field-inversion data.

\subsection{A Posteriori Training: KAN versus NN}
\label{sec:aposteriori_training}

In Stage~I, the $[2,5,1]$ \ac{KAN} is trained \textit{a posteriori} on the training geometry $\alpha = 1.0$. As a reference, an \ac{NN} is trained with the same objective and adjoint-based procedure. The \ac{NN} is fully connected, with two hidden layers of 16 neurons each and 337 trainable parameters, compared with 150 for the \ac{KAN}.
% \ac{DAFoam}

\begin{figure}[t]
    \centering
    \includegraphics[width=0.85\linewidth]{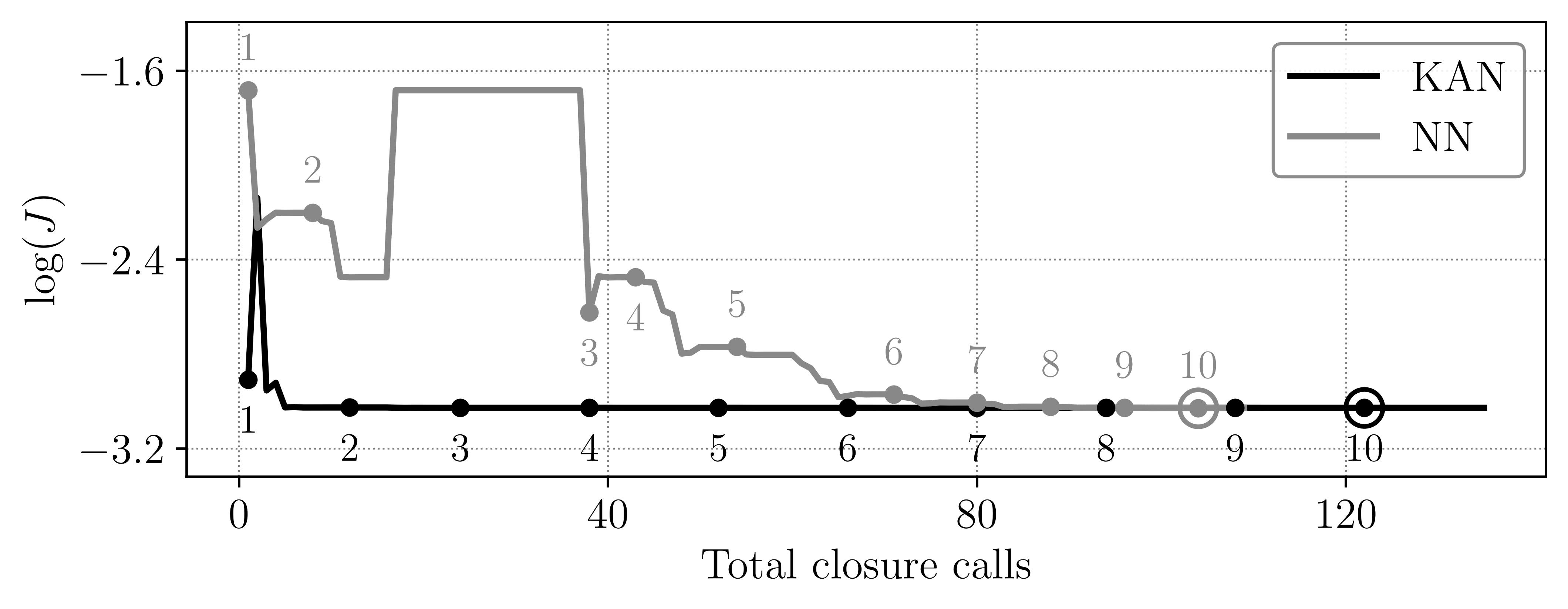}
    \caption{History of the Stage~I objective $J_{\mathrm{I}}$ for the \ac{KAN} (black line) and \ac{NN} (gray line) at $\alpha = 1.0$. Each closure call corresponds to one primal and one adjoint solve. Dots mark the first closure call of each L-BFGS epoch, labeled with the epoch number; open circles mark the selected models, taken at the first closure call of the tenth epoch.}
    \label{fig:learning_curve}
\end{figure}
% in \ac{DAFoam}

\begin{figure}[b]
    \centering
    \includegraphics[width=0.98\linewidth]{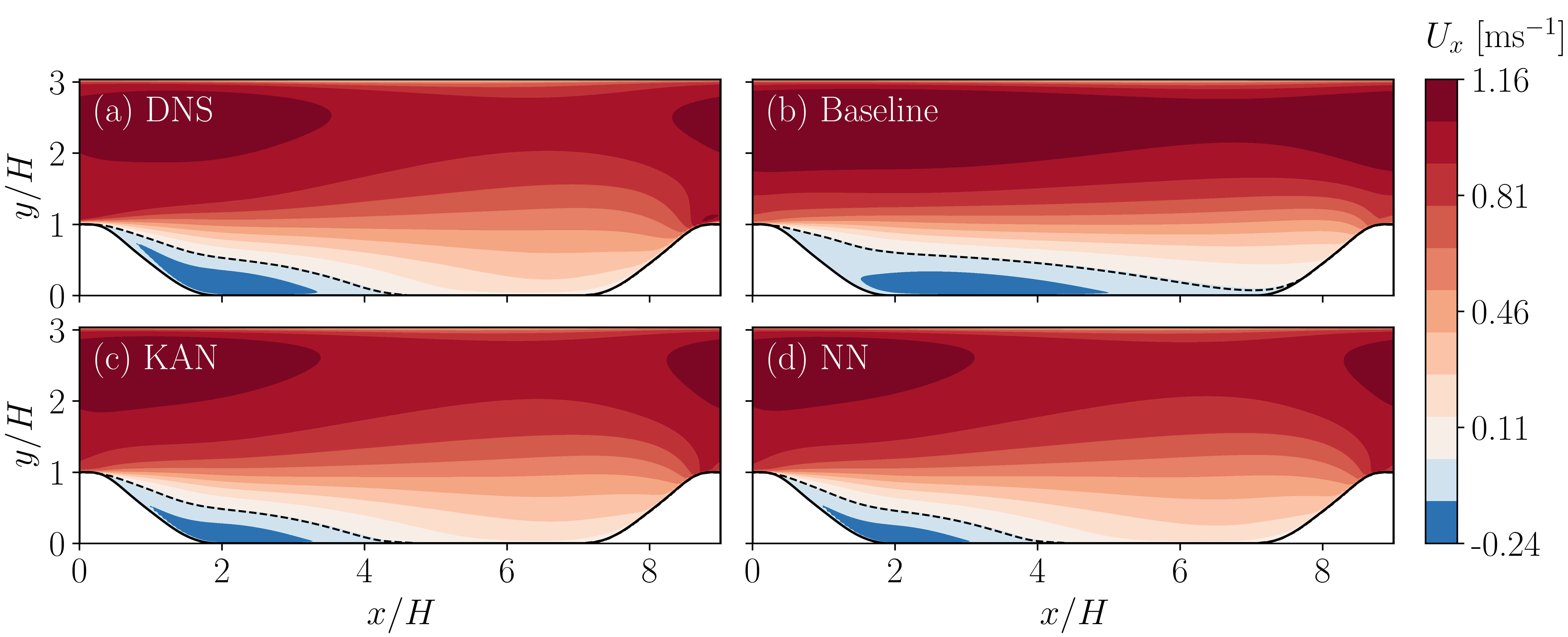}
    \caption{Streamwise velocity $U_x$ at $\alpha = 1.0$ for (a) \ac{DNS}, (b) baseline $k$--$\omega$ SST, (c) \ac{KAN}, and (d) \ac{NN}. The dashed line marks $U_x = 0$.}
    \label{fig:ux_contour_2x2}
\end{figure}

Figure~\ref{fig:learning_curve} shows the learning curves of the Stage~I objective $J_{\mathrm{I}}$ in Eq.~\eqref{eq:stage1_obj} for both models, where each \textit{closure call} corresponds to one primal and one adjoint solve. Both models are trained for 10 L-BFGS epochs, and the number of closure calls per epoch varies with the line search. The \ac{NN} converges more slowly because of its smaller learning rate, as the training setup is otherwise identical. The trained models are selected at the first closure call of the tenth epoch, closure call 122 for the \ac{KAN} and 105 for the \ac{NN}, marked by the open circles. There, they reach objective values of $9.37\times10^{-4}$ (\ac{KAN}) and $9.34\times10^{-4}$ (\ac{NN}).
% demonstrating that the KAN architecture is compatible with adjoint-based optimization 
% in \ac{DAFoam},  \ac{DAFoam} 

% AI
The selected models are then deployed in a standalone \ac{RANS} simulation of the same case, $\alpha = 1.0$. Figure~\ref{fig:ux_contour_2x2} compares the streamwise velocity $U_x$ of (a) the \ac{DNS}, (b) the baseline model, and the trained (c) \ac{KAN} and (d) \ac{NN}. The baseline model overpredicts the extent of the recirculation bubble, marked by the $U_x = 0$ contour, and reattaches too far downstream. Both corrected models shorten the bubble to close agreement with the \ac{DNS} and also recover the high-velocity region of the free stream, which extends over the entire domain length in the baseline. Their $U_x$ fields are similar, consistent with their close final objective values. A quantitative comparison, including the compressed and symbolic models and field inversion, follows in Sec.~\ref{sec:training_case}.
% evaluated with the bulk velocity matched to $Re = 5600$ (Sec.~\ref{subsubsec: RANS Setup}).

\subsection{Model Compression and Symbolic Extraction}
\label{sec:compression}

\begin{figure}[b]
    \centering
    \includegraphics[trim=3.4cm 2.5cm 2.7cm 2.7cm, clip=true, 
        width=0.7\linewidth]{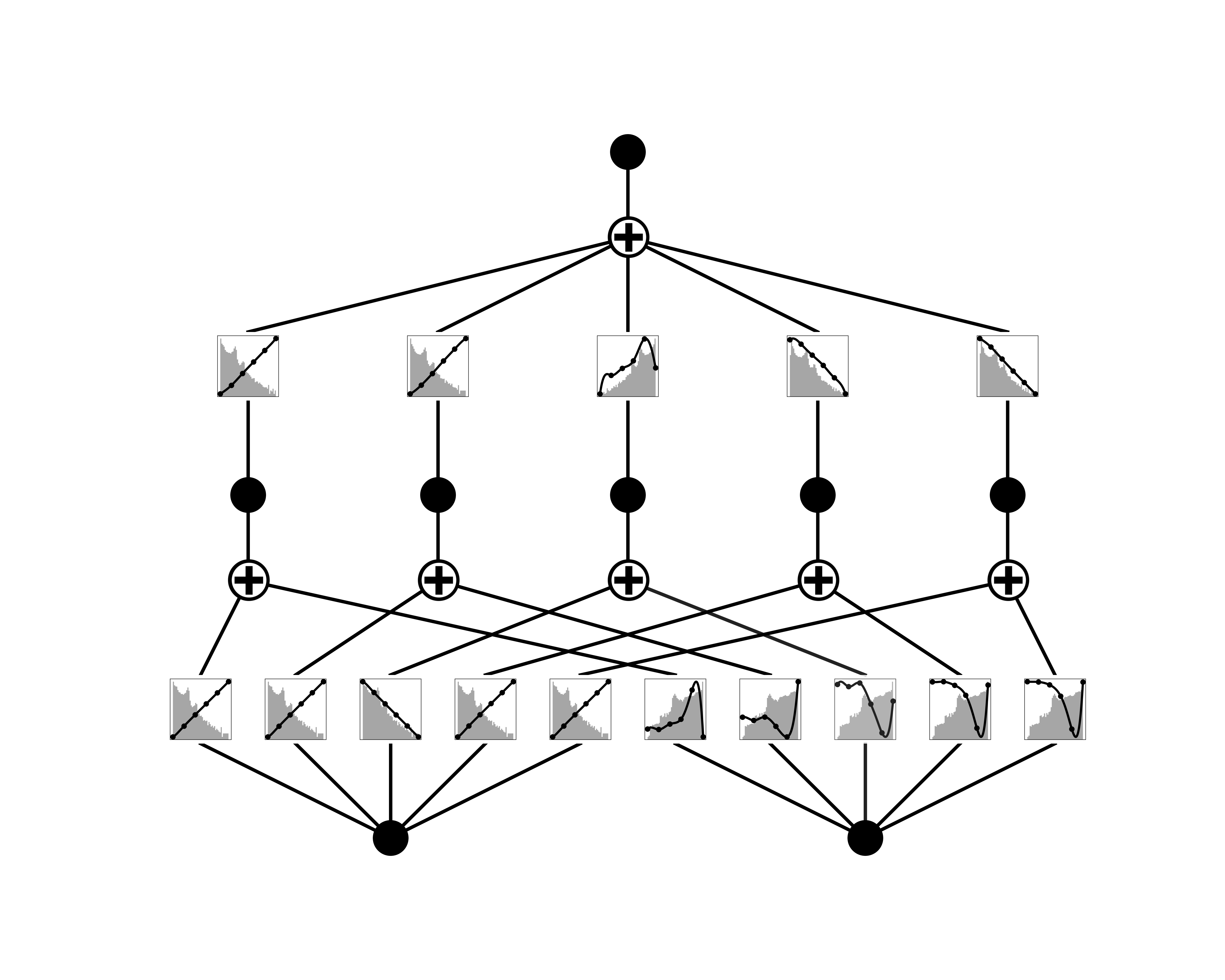}
    \caption{Large-KAN after \textit{a posteriori} training in Stage~I. All 15 edge functions are active. The input nodes are $I_1$ (left) and $I_2$ (right), and the output node gives $\hat{\beta}$.}
    \label{fig:large-KAN}
\end{figure}

The large-KAN obtained in Stage~I would still be considered a black-box model owing to its complexity, as shown in Fig.~\ref{fig:large-KAN}. In this section, it is compressed and converted into a symbolic formula through Stages~II and~III, using its input--output dataset $(I_1, I_2, \hat{\beta})^{\mathrm{I}}$ at closure call 122.

\begin{figure}[t]
    \centering    
    \includegraphics[width=0.5\linewidth]{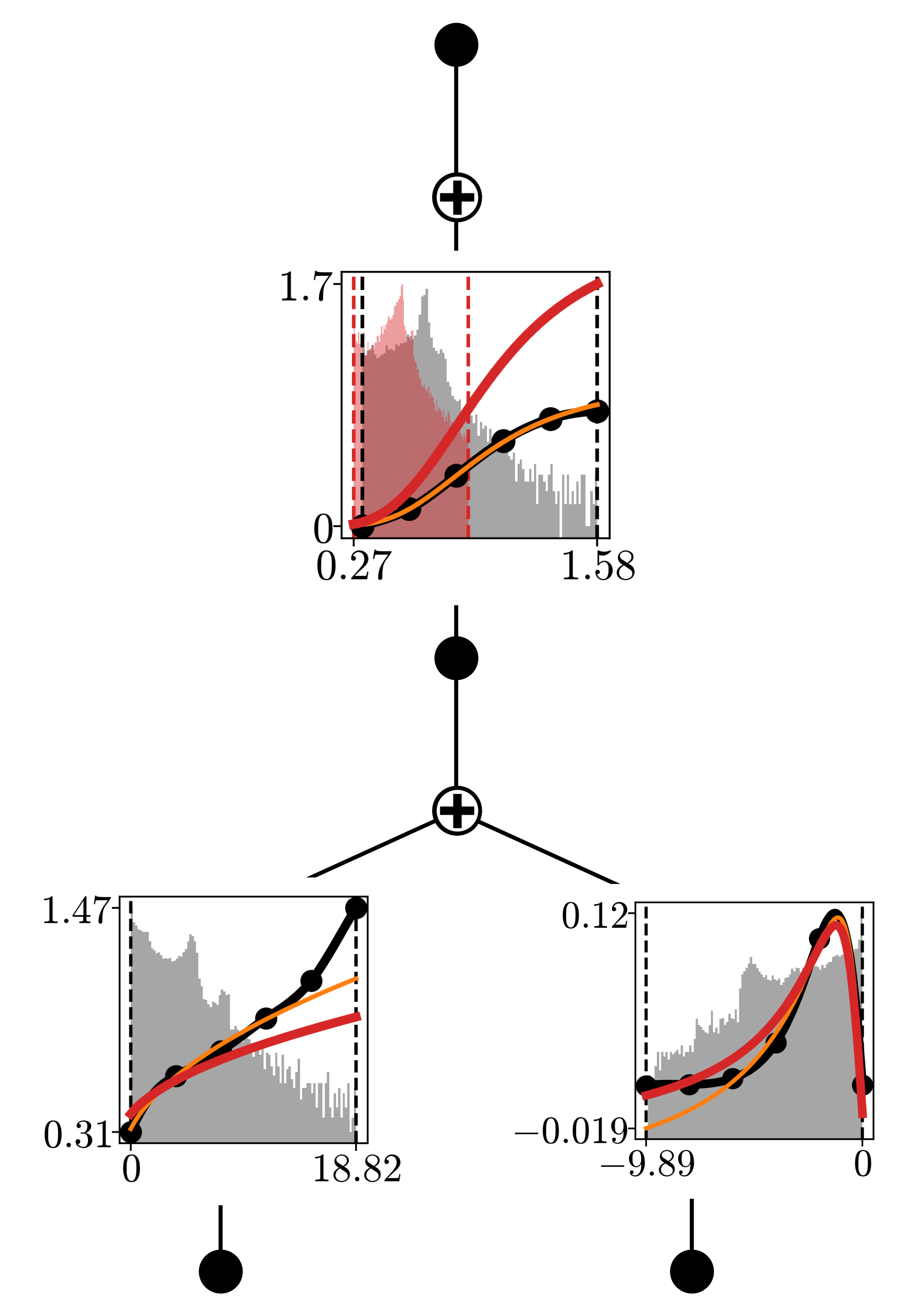}
    \caption{Small-KAN (black) with individual symbolic fits (orange) and the symbolic model after joint training (red). Inputs $I_1$ (left) and $I_2$ (right), output $\hat{\beta}$ (top). Histograms (log scale) show the input sample distribution of each edge, shared by the small-KAN and the individual fits (gray), and of the symbolic model (red).}
    \label{fig:kan_prune_symbolic}
\end{figure}

\begin{figure}[t]
    \centering    \includegraphics[width=0.9\linewidth]{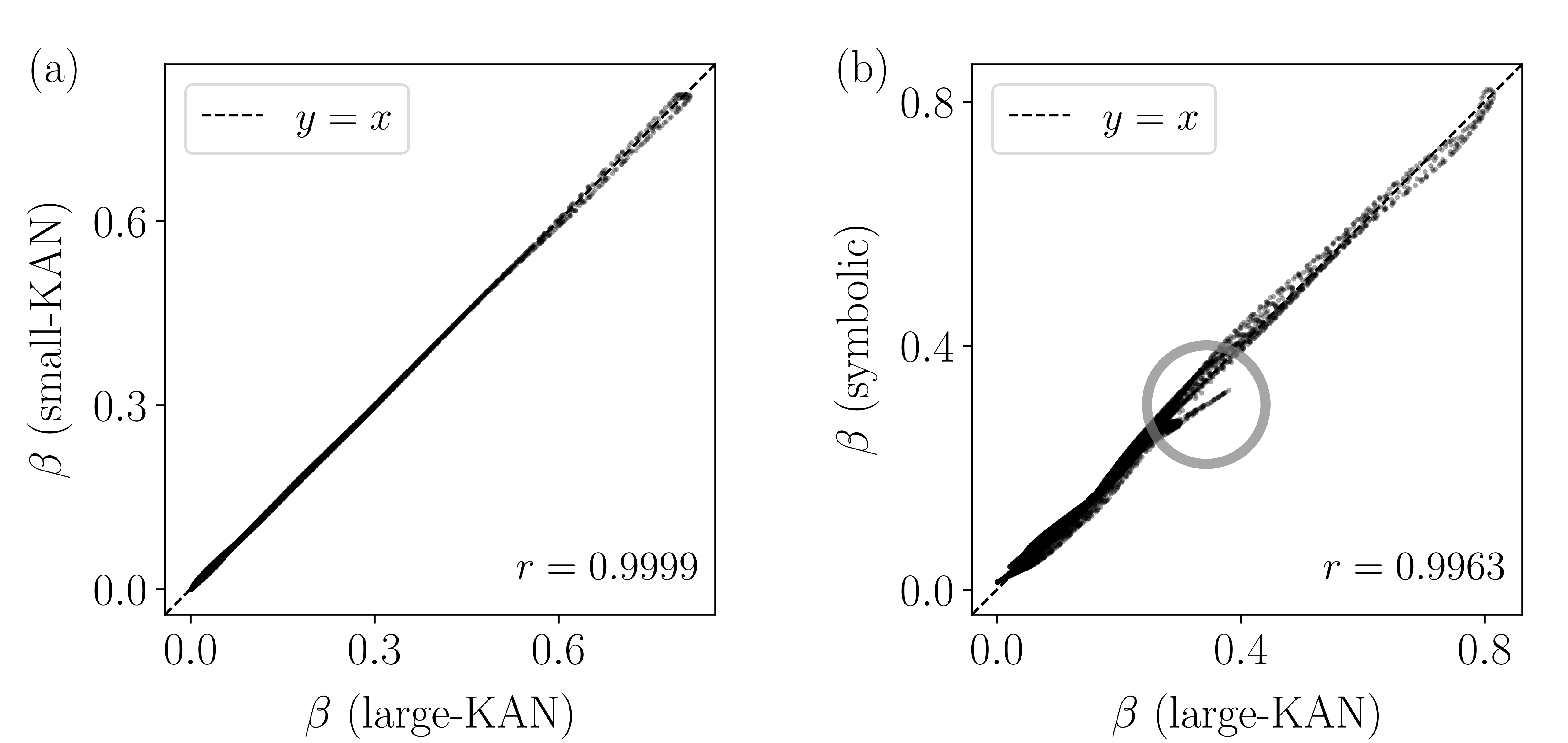}
    \caption{Parity plots of $\hat{\beta}$ of the large-KAN against (a) the small-KAN, $r = 0.9999$, and (b) the symbolic model, $r = 0.9963$. The dashed line denotes perfect agreement, and the circle marks the cells with the largest deviations of the symbolic model.}
    \label{fig:beta_scatter}
\end{figure}

\begin{figure}[b]
    \centering
    \includegraphics[width=0.98\linewidth]{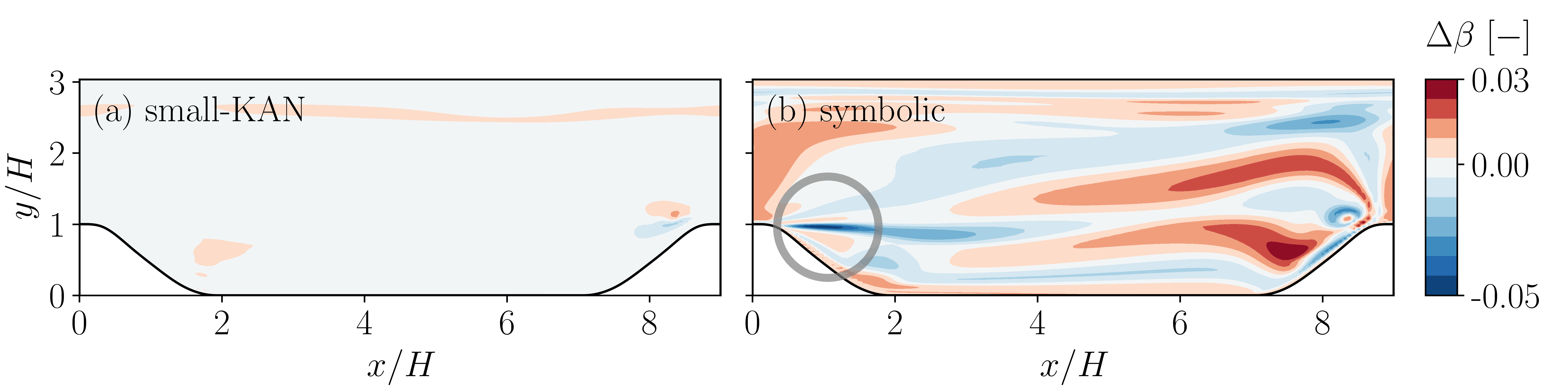}
    \caption{Difference $\Delta\hat{\beta} = \hat{\beta}_{\text{compressed}} - \hat{\beta}_{\text{large}}$ between the compressed models, (a) the small-KAN and (b) the symbolic model, and the large-KAN at $\alpha = 1.0$. The circle marks the cells circled in Fig.~\ref{fig:beta_scatter}(b).}
    \label{fig:beta_diff}
\end{figure}

In Stage~II (Sec.~\ref{subsec: Stage 2}), the large-KAN is compressed by regularized retraining and pruning. The resulting small-KAN, with activations shown by the black splines in Fig.~\ref{fig:kan_prune_symbolic}, has the structure $[2,1,1]$, i.e. 3 edge functions with 30 trainable parameters, compared with 15 and 150 for the large-KAN. It reproduces the correction of the large-KAN with a correlation coefficient of $r = 0.9999$. As shown in Fig.~\ref{fig:beta_scatter}(a), its predictions lie almost on the identity line, and Fig.~\ref{fig:beta_diff}(a) shows that the difference is negligible throughout the domain. This indicates that most edges of the large-KAN are redundant, consistent with the repeated edge-function shapes in Fig.~\ref{fig:large-KAN}. The small-KAN, however, still uses B-spline edge functions and therefore does not yet provide a closed-form expression.

In Stage~III (Sec.~\ref{subsec:stage3}), the small-KAN is converted into a symbolic model. Its edge functions are first fitted individually with symbolic functions, and their affine parameters are then trained jointly.
% , shown by the orange and red lines in Fig.~\ref{fig:kan_prune_symbolic}, respectively.

For the individual fit, Table~\ref{tab:symbolic_suggestions} lists, for each edge, the three candidates with the highest $R^2$, together with their coefficients $(a,b,c,d)$ of Eq.~\eqref{eq:affine_fit}. For the $I_1$ edge function ($\phi_{1,1,1}$), we select $\sqrt{\xi}$, although $\xi(\xi^2+1)$ has a slightly higher $R^2$, because the output of $\sqrt{\xi}$ grows more slowly as $I_1$ increases. For the $I_2$ edge function ($\phi_{1,1,2}$), we adopt $\xi/(\xi^2+1)$, as its $R^2$ is noticeably higher than that of the other candidates. For the output edge function ($\phi_{2,1,1}$), we opt for the Hill function $\xi^3/(\xi^3+1)$. Although $\tanh \xi$ has the highest $R^2$ in the individual fit, it no longer reproduces the small-KAN accurately once $d$ is set to zero in the joint training, which ensures that $\hat{\beta}$ contains no constant correction independent of the inputs. The periodic $\sin \xi$ is not considered, as it would make $\hat{\beta}$ oscillate for inputs outside the sampled range. The selected individual fits are shown by the orange lines in Fig.~\ref{fig:kan_prune_symbolic}. They agree well with the small-KAN (black lines) where the samples are dense, as indicated by the gray histograms, but deviate at large $I_1$ and strongly negative $I_2$, where few samples are available.

% Requires: \usepackage{booktabs, multirow}
\begin{table}[t]
  \centering
  \setlength{\tabcolsep}{8pt}
  \caption{Top three symbolic candidates per KAN edge, ranked by $R^2$ and fitted as $\phi(\xi) = c\,f(a \xi + b) + d$. Selected functions are shown in bold.}
  \label{tab:symbolic_suggestions}
  \begin{ruledtabular}
  \begin{tabular*}{\linewidth}{@{\extracolsep{\fill}} c l c r r r r @{}}
  % \begin{tabular}{c l c r r r r}
    % \toprule
    Edge $(l,j,i)$ & $f(\xi)$ & $R^2$ & $a$ & $b$ & $c$ & $d$ \\
    \midrule
    \multirow{3}{*}{$\phi_{1,1,1}$} & $\xi(\xi^2+1)$ & $0.9836$ & $-0.180$ & $1.40$ & $-0.0974$ & $0.717$ \\
     & $\boldsymbol{\sqrt \xi}$ & $0.9717$ & $5.31$ & $4.67$ & $0.0971$ & $0.112$ \\
     & $\ln \xi$ & $0.9658$ & $0.781$ & $7.83$ & $0.753$ & $-1.20$ \\
    \midrule
    \multirow{3}{*}{$\phi_{1,1,2}$} & $\boldsymbol{\xi/(\xi^2+1)}$ & $0.9842$ & $-0.701$ & $0.210$ & $0.368$ & $-0.0700$ \\
     & $e^{-\xi^2}$ & $0.8901$ & $-0.751$ & $-1.21$ & $0.103$ & $0.0173$ \\
     & $\tanh^2 \xi$ & $0.8858$ & $-0.793$ & $-1.26$ & $-0.107$ & $0.121$ \\
    \midrule
    \multirow{3}{*}{$\phi_{2,1,1}$} & $\tanh \xi$ & $0.9998$ & $-2.41$ & $2.05$ & $-0.445$ & $0.385$ \\
     & $\sin \xi$ & $0.9993$ & $-2.60$ & $5.40$ & $0.395$ & $0.400$ \\
     & $\boldsymbol{\xi^3/(\xi^3+1)}$ & $0.9992$ & $1.18$ & $-0.163$ & $1.02$ & $0.000221$ \\
    % \bottomrule
  % \end{tabular}
  \end{tabular*}
  \end{ruledtabular}
\end{table}

Once the symbolic functions are selected, the affine parameters of all symbolic edges are trained simultaneously to reduce their compounded errors. Since each edge was fitted using only its own input--output samples, the network as a whole does not necessarily predict $\hat{\beta}$ accurately. For the training, the $(I_1, I_2, \hat{\beta})^{\mathrm{I}}$ dataset is used with $\hat{\beta}$ as the target. The trained symbolic edge functions are shown by the red lines in Fig.~\ref{fig:kan_prune_symbolic} and deviate considerably from the individual fits (orange). In particular, the first-layer edges shift the input distribution of the output edge to a narrower range, shown by the red histogram, and the output edge deviates substantially as it adapts to this distribution. The resulting closed-form expression is
\begin{subequations}
\label{eq:symbolic}
  \begin{alignat}{2}
    &A(I_1)                &&= 0.06275\,\sqrt{5.298\, I_1 + 4.683} + 0.1438,
    \label{eq:symbolic_A} \\[6pt]
    &B(I_2)                &&= 0.2925\,\frac{0.09230 - 0.7469\, I_2}
                              {\left(0.09230 - 0.7469\, I_2\right)^2 + 1} - 0.03840,
    \label{eq:symbolic_B} \\[6pt]
    &C(I_1, I_2)           &&= A(I_1) + B(I_2),
    \label{eq:symbolic_u} \\[6pt]
    &\hat{\beta}(I_1, I_2) &&= 2.091\,\frac{\left(1.103\, C(I_1, I_2) - 0.1132\right)^3}
                              {\left(1.103\, C(I_1, I_2) - 0.1132\right)^3 + 1},
    \label{eq:symbolic_beta}
  \end{alignat}
\end{subequations}
\noindent where $A$ and $B$ are the $I_1$ and $I_2$ edge functions and $C$ is the output of the first \ac{KAN} layer (i.e. $h_{2,1}$). With $d$ of the output edge fixed to zero during the training, the three symbolic functions contain 11 coefficients in total, a further reduction from the 30 parameters of the small-KAN. The symbolic model reproduces the correction of the large-KAN with $r = 0.9963$, slightly lower than the small-KAN, since each edge is restricted to a prescribed functional form. The largest deviations form a separate branch below the identity line in Fig.~\ref{fig:beta_scatter}(b), marked by the circle. These samples lie in the thin separated shear layer just downstream of the hill crest, as circled in Fig.~\ref{fig:beta_diff}(b). Outside this region, the samples remain close to the identity line in Fig.~\ref{fig:beta_scatter}(b), as the larger values of $\Delta\hat{\beta}$ in Fig.~\ref{fig:beta_diff}(b) occur mainly where $\hat{\beta}$ itself is large. Despite such differences in $\hat{\beta}$, the flow prediction of the symbolic model is very similar to those of the small-KAN and the large-KAN, as discussed in Sec.~\ref{sec:training_case}.
% \red{Outside this region, $\Delta\hat{\beta}$ remains small.}

The symbolic model provides additional insight into the dependence of the learned correction on the strain and rotation invariants. Within the training-data ranges, $0 \leq I_1 \leq 18.82$ and $-9.89 \leq I_2 \leq 0$, the strain-dependent component satisfies $0.279 \leq A(I_1) \leq 0.785$, while the rotation-dependent component satisfies $-0.0116 \leq B(I_2) \leq 0.108$, reaching its maximum at $I_2 \approx -1.22$. Assuming independent variation of the invariants within these ranges, the combined function is bounded by $0.267 \leq C(I_1,I_2) \leq 0.893$, resulting in $0.0126 \leq \hat{\beta}(I_1,I_2) \leq 0.833$. Thus, the symbolic correction always enhances the \ac{TKE} production within this domain. 

Beyond the training domain, considering the physically admissible conditions $I_1 \geq 0$ and $I_2 \leq 0$, the components satisfy $A(I_1) \geq 0.279$ and $-0.0384 < B(I_2) \leq 0.108$. Consequently, $C(I_1,I_2) > 0.241$, yielding $0.00743 < \hat{\beta}(I_1,I_2) < 2.091$, corresponding to a $0.743\%$--$209.1\%$ increase in \ac{TKE} production relative to the baseline production term. Moreover, the argument of the output edge function in Eq.~\eqref{eq:symbolic_beta} satisfies $1.103\,C - 0.1132 > 0$, so that its singularity at $-1$ is never reached. Therefore, the symbolic model guarantees a strictly positive and bounded correction throughout the physically admissible invariant domain. However, the strictly positive correction may limit its applicability to flows where the baseline model overpredicts \ac{TKE} production, as the correction cannot directly reduce the production term.

\subsection{Training-Case Performance and Non-Uniqueness of the Correction}
\label{sec:training_case}

This section compares the flow predictions of the models in Table~\ref{tab: sim_cases} on the training geometry $\alpha = 1.0$ with the \ac{DNS} and examines the corresponding correction fields. We omit the small-KAN from the remaining results, since its flow predictions are indistinguishable from those of the large-KAN, consistent with their nearly identical corrections. Here, the results of the large-KAN thus also represent the small-KAN.

\begin{figure}[b]
    \centering
    \includegraphics[width=0.95\linewidth]{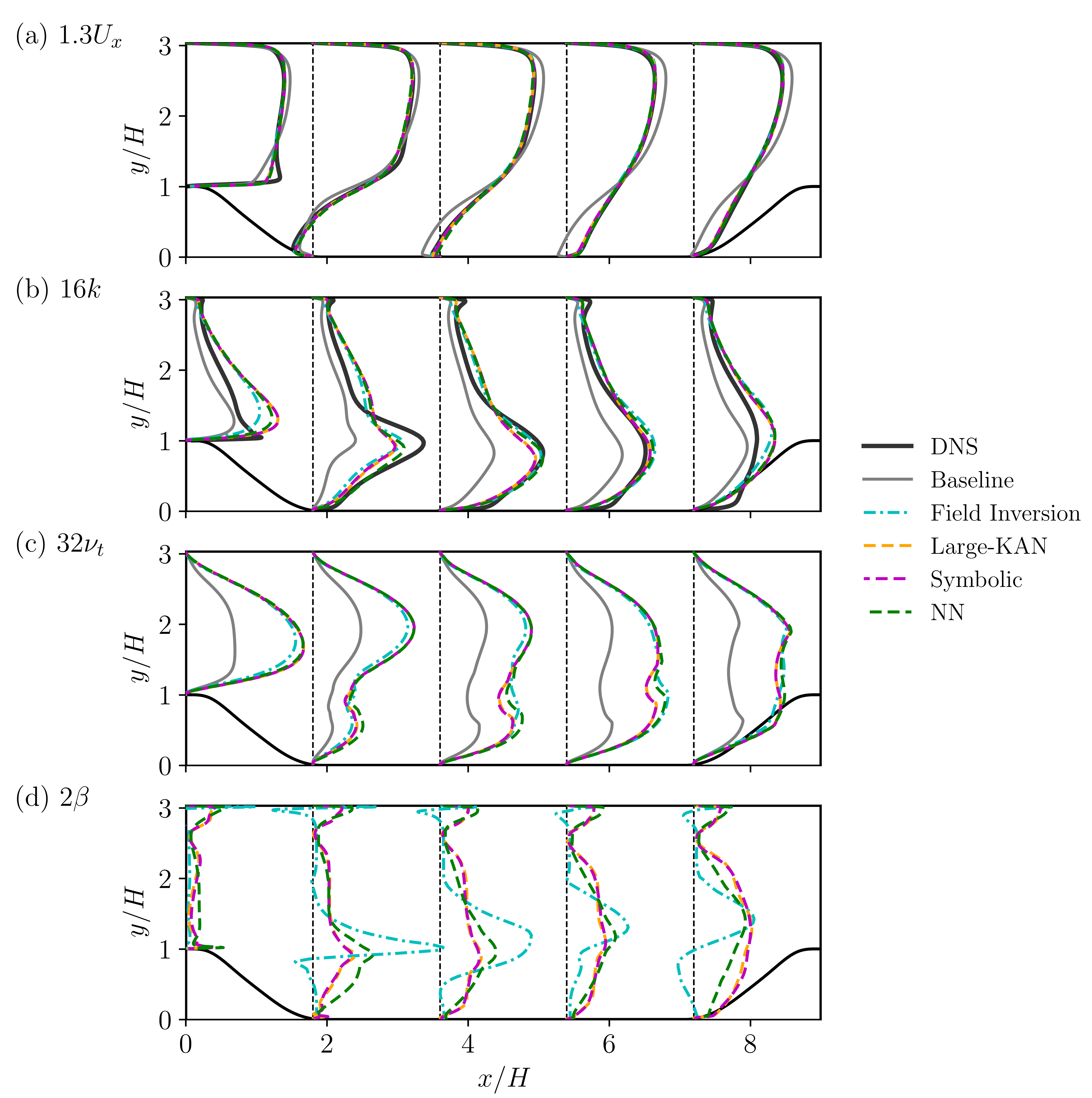}
    \caption{Vertical profiles of (a) $U_x$, (b) $k$, (c) $\nu_t$, and (d) $\beta$ at five streamwise positions for the \ac{DNS}, the baseline model, field inversion, the large-KAN, the symbolic model, and the \ac{NN} at $\alpha = 1.0$. The profiles are scaled by the factors indicated in each panel.}
    \label{fig:profiles_combined}
\end{figure}

The flow predictions are first compared through vertical profiles of $U_x$ and $k$ at five streamwise positions in Fig.~\ref{fig:profiles_combined}(a) and (b). All corrected models bring the $U_x$ profiles close to the \ac{DNS} at all positions, both in the recirculation region and in the free stream, where the baseline overpredicts the velocity. The profiles of the large-KAN and the symbolic model practically coincide, which confirms that the symbolic extraction preserves the flow prediction of the large-KAN. The $k$ profiles are improved as well: the baseline underpredicts $k$ in the shear layer, which the corrected models largely recover. Since $k$ is not included in the objective $J_\mathrm{I}$ in Eq.~\eqref{eq:stage1_obj}, this improvement is not enforced by the training. The largest remaining discrepancy occurs at the first position near the hill crest, where all corrected models overpredict $k$.

\begin{figure}[b]
    \centering
    \includegraphics[width=0.95\linewidth]{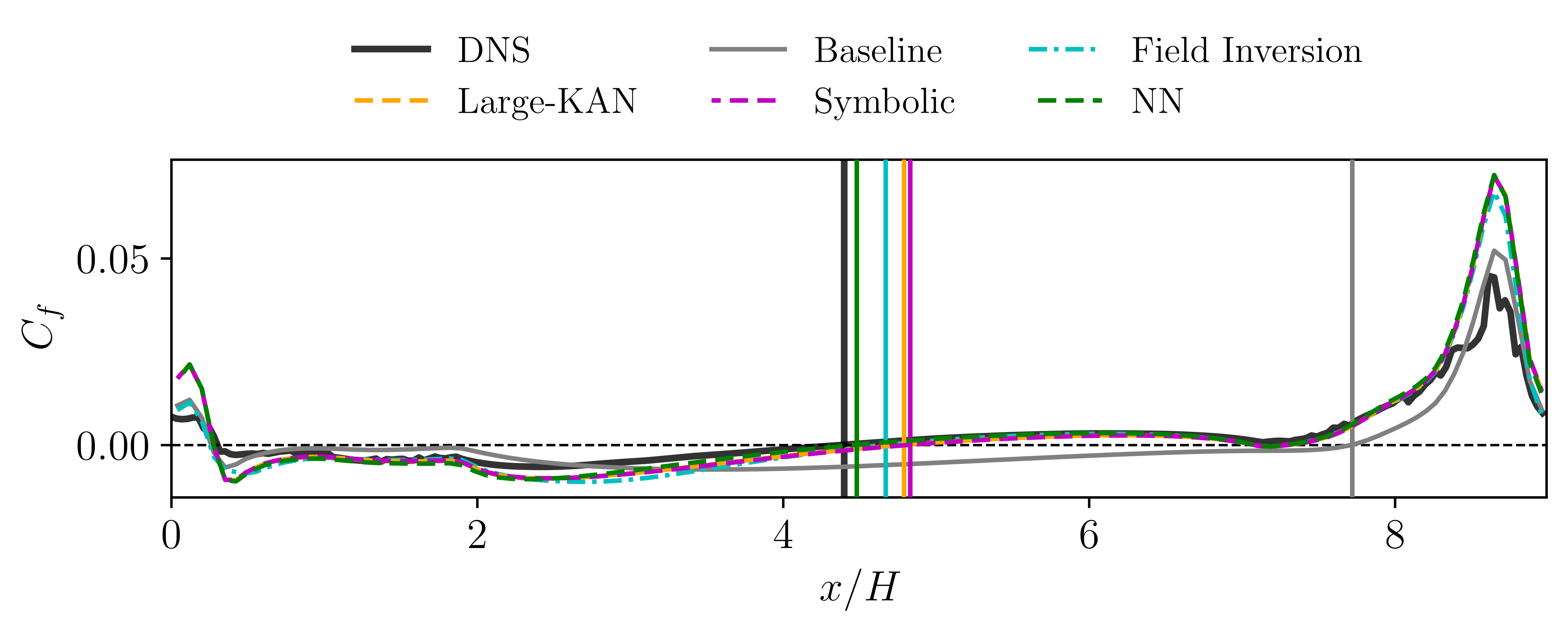}
    \caption{Skin-friction coefficient $C_f = \tau_w / (\frac{1}{2} U_b^2)$ along the lower wall for the \ac{DNS}, the baseline model, field inversion, the large-KAN, the symbolic model, and the \ac{NN} at $\alpha = 1.0$, where $\tau_w$ is the kinematic wall shear stress and $U_b$ the bulk velocity. The vertical lines mark the reattachment points.}
    \label{fig:wall_shear}
\end{figure}

Figure~\ref{fig:wall_shear} shows $C_f$ along the lower wall, with the reattachment points marked by vertical lines. The baseline model reattaches $75\%$ further downstream than the \ac{DNS}. This is consistent with the underprediction of turbulence production in the separated shear layer, which results in a considerably lower $\nu_t$ than for the corrected models as shown in Fig.~\ref{fig:profiles_combined}(c), and thus insufficient momentum exchange across the shear layer. All corrected models move the reattachment point close to the \ac{DNS}, with the \ac{NN} closest at $+1.8\%$ and the other models between $+6.1\%$ and $+9.8\%$. At the downstream hill, all corrected models overpredict the peak of $C_f$, whereas the baseline is closer to the \ac{DNS} there. The total drag, given by the body force required to maintain the bulk velocity, is underpredicted by $26\%$ by the baseline, whereas the learned models deviate from the \ac{DNS} by only $+1.7\%$ to $+2.9\%$. The reattachment lengths and drag values of all models are listed in Table~\ref{tab:reattachment_and_body_force} in the appendix.

Although the corrected models give similar flow predictions, their correction fields differ markedly, as shown by the profiles of $\beta$ in Fig.~\ref{fig:profiles_combined}(d). The field-inversion correction is concentrated in narrow peaks in the shear layer and near the wall, and is close to zero elsewhere. This is clearest at $x/H = 1.8$. The learned models, on the other hand, distribute the correction more broadly over the channel height. They also differ from each other, most visibly at $x/H = 1.8$ and $7.2$. In contrast, the resulting $\nu_t$ profiles in Fig.~\ref{fig:profiles_combined}(c) are much closer to each other. This illustrates the non-uniqueness of the inverse problem. Since $\beta$ affects the velocity only indirectly, through the augmented production term $\tilde{P}_k$ in Eq.~\eqref{eq:augmented_Pk} and the resulting $\nu_t$, different correction fields can yield a similar $\nu_t$ and hence a similar velocity field. 

This non-uniqueness has implications for using field inversion to generate training data. Since $\beta$ is treated as an independent degree of freedom in each cell, the inferred field is only one of many that reproduce the reference velocity, and it is not necessarily a function of the chosen input features. A model trained \textit{a priori} on such a field may therefore be unable to learn the input--output relation, as also noted by \citet{Holland2019}. In the \textit{a posteriori} training, in contrast, the constraint $\beta = \mathcal{F}(I_1, I_2)$ reduces the degrees of freedom from one per cell to the model parameters, so that only corrections representable as functions of the inputs are considered. However, the non-uniqueness is not removed: the large-KAN and the \ac{NN}, trained with the same objective and data, still learn different corrections as seen in Fig.~\ref{fig:profiles_combined}(d).
% \red{also vs NN talk; field inversion where $\hat{\beta}$ is treated as an independent degree of freedom; constraint reduces the effective dimensionality} 

\begin{figure}[t]
    \centering
    \includegraphics[height=0.65\linewidth]{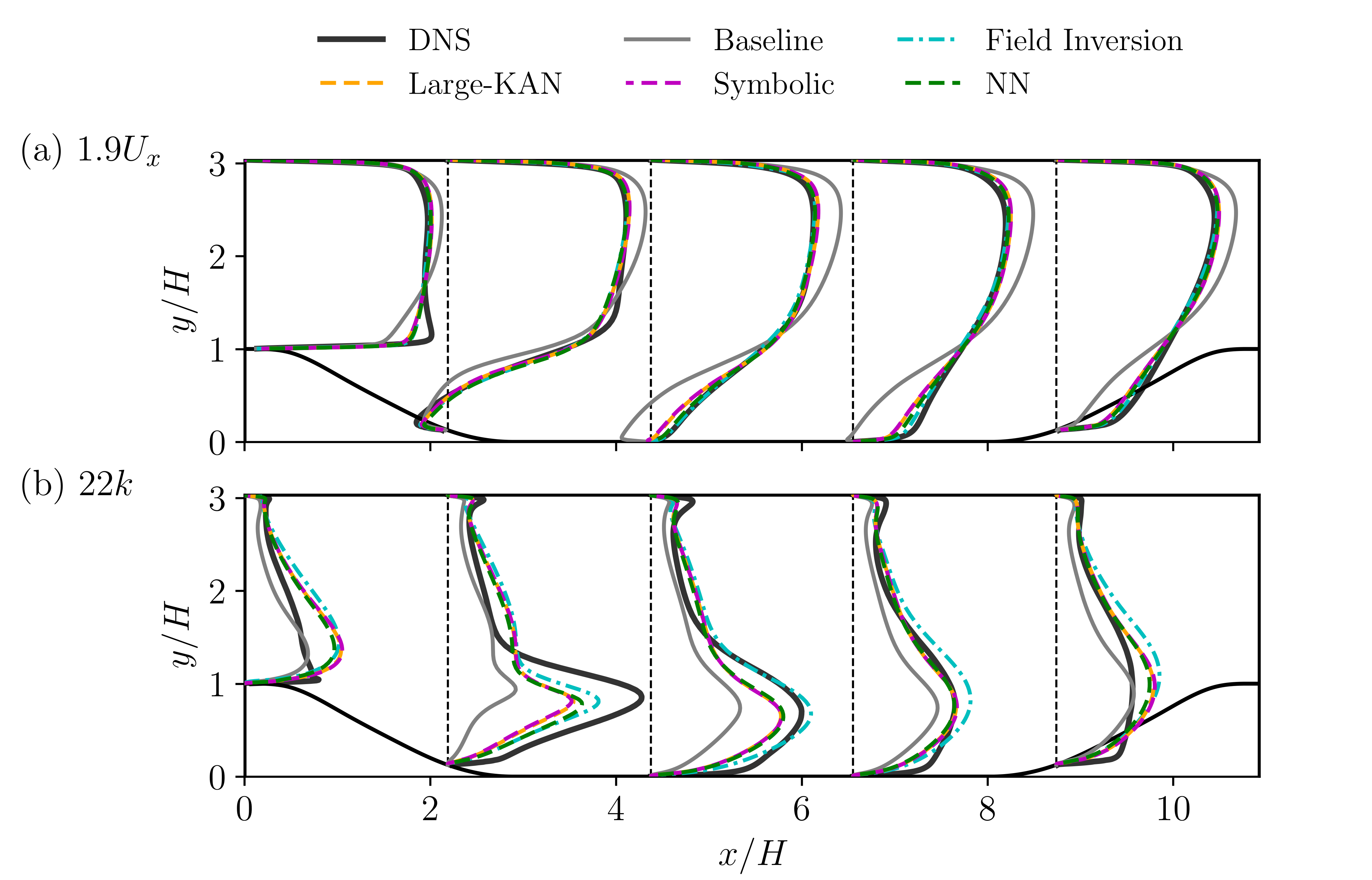}
    \caption{Vertical profiles of (a) $U_x$ and (b) $k$ at five streamwise positions for the \ac{DNS}, the baseline model, field inversion, the large-KAN, the symbolic model, and the \ac{NN} at $\alpha = 1.5$. The learned models are trained on $\alpha = 1.0$. The profiles are scaled by the factors indicated in each panel.}
    \label{fig:gen_profiles_15}
\end{figure}

\subsection{Generalization to Unseen Hill Geometries}
\label{sec:generalizability}

The large-KAN, the symbolic model, and the \ac{NN} trained on $\alpha = 1.0$ are applied to the steeper hills with $\alpha = 0.5$ and $0.75$ and the gentler hills with $\alpha = 1.25$ and $1.5$. Field inversion, in contrast, is performed separately for each geometry and serves as a case-specific reference. The profiles for the steepest and gentlest geometries, $\alpha=0.5$ and $\alpha=1.5$, are discussed here, while those for the intermediate geometries, $\alpha=0.75$ and $\alpha=1.25$, are provided in the Appendix.
% in Figs.~\ref{fig:gen_profiles_075} and~\ref{fig:gen_profiles_125} 

\begin{figure}[t]
    \centering
    \includegraphics[height=0.65\linewidth]{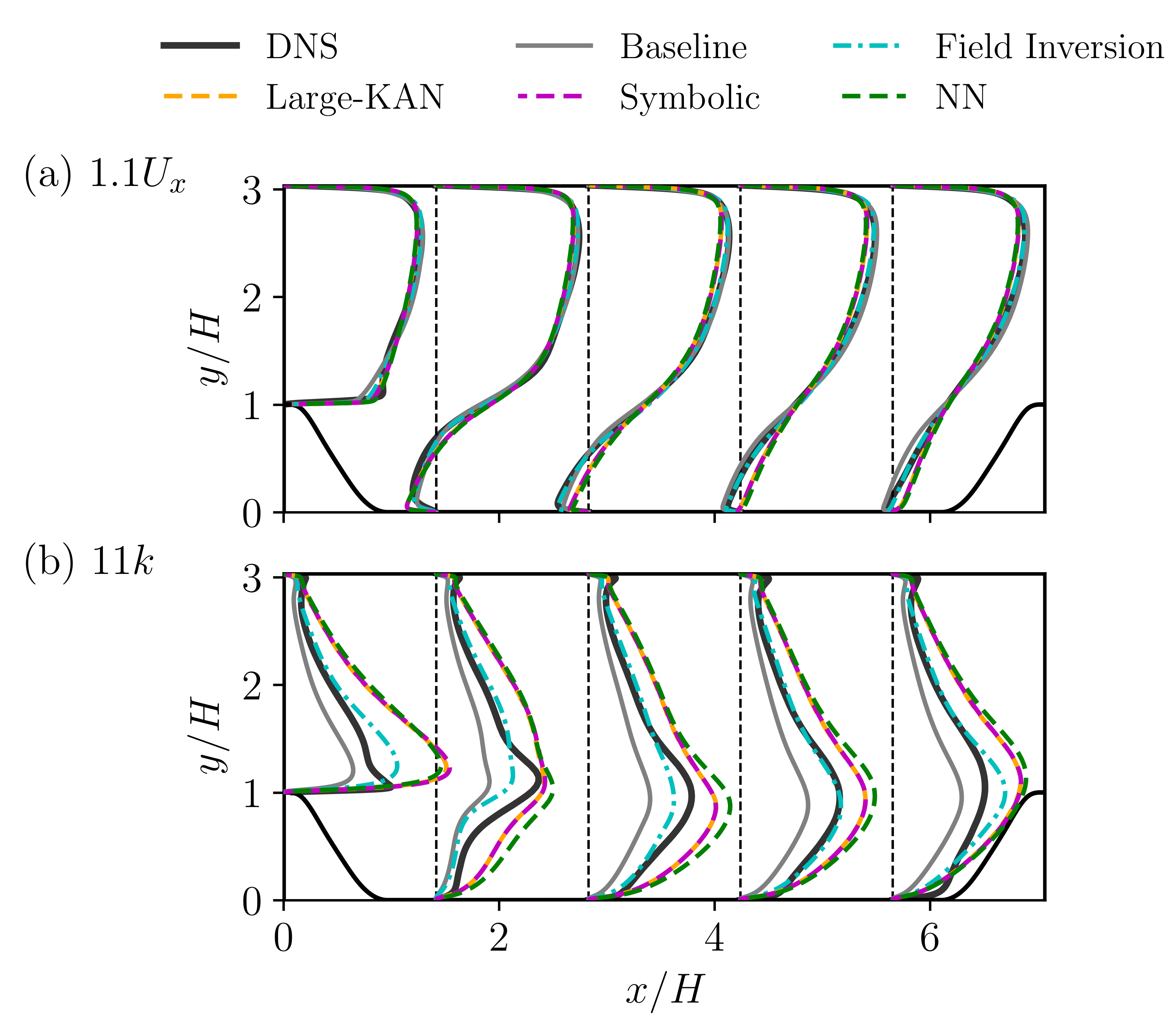}
    \caption{Vertical profiles of (a) $U_x$ and (b) $k$ at five streamwise positions for the \ac{DNS}, the baseline model, field inversion, the large-KAN, the symbolic model, and the \ac{NN} at $\alpha = 0.5$. The learned models are trained on $\alpha = 1.0$. The profiles are scaled by the factors indicated in each panel.}
    \label{fig:gen_profiles_05}
\end{figure}

Figures~\ref{fig:gen_profiles_15} and~\ref{fig:gen_profiles_05} show the profiles of $U_x$ and $k$ for $\alpha = 1.5$ and $\alpha = 0.5$. For both geometries and flow quantities, the profiles of the large-KAN and the symbolic model coincide, and those of the \ac{NN} are close to them, whereas field inversion, which is optimized for each geometry, behaves differently. For $U_x$, the baseline strongly overpredicts the extent of the recirculation region at $\alpha=1.5$, while all corrected models bring the profiles close to the \ac{DNS}. At $\alpha=0.5$, in contrast, the baseline profiles already agree well with the \ac{DNS}, and the learned models provide no clear improvement, whereas field inversion improves the agreement. For $k$, at $\alpha=1.5$, the baseline underpredicts $k$ across the domain, consistent with the delayed reattachment observed in the $U_x$ profiles. The learned models predict $k$ close to the \ac{DNS}, except at the second profile, where all models, including field inversion, underpredict the peak in the shear layer. At $\alpha=0.5$, the baseline also underpredicts $k$, while the learned models consistently overpredict it across the profiles, leading to earlier reattachment. Field inversion, in contrast, remains close to the \ac{DNS}. Similar but less pronounced behavior is observed for $\alpha=0.75$ and $\alpha=1.25$, resembling that of $\alpha=0.5$ and $\alpha=1.5$, respectively.

\begin{figure}[t]
    \centering
    \includegraphics[height=0.48\linewidth]{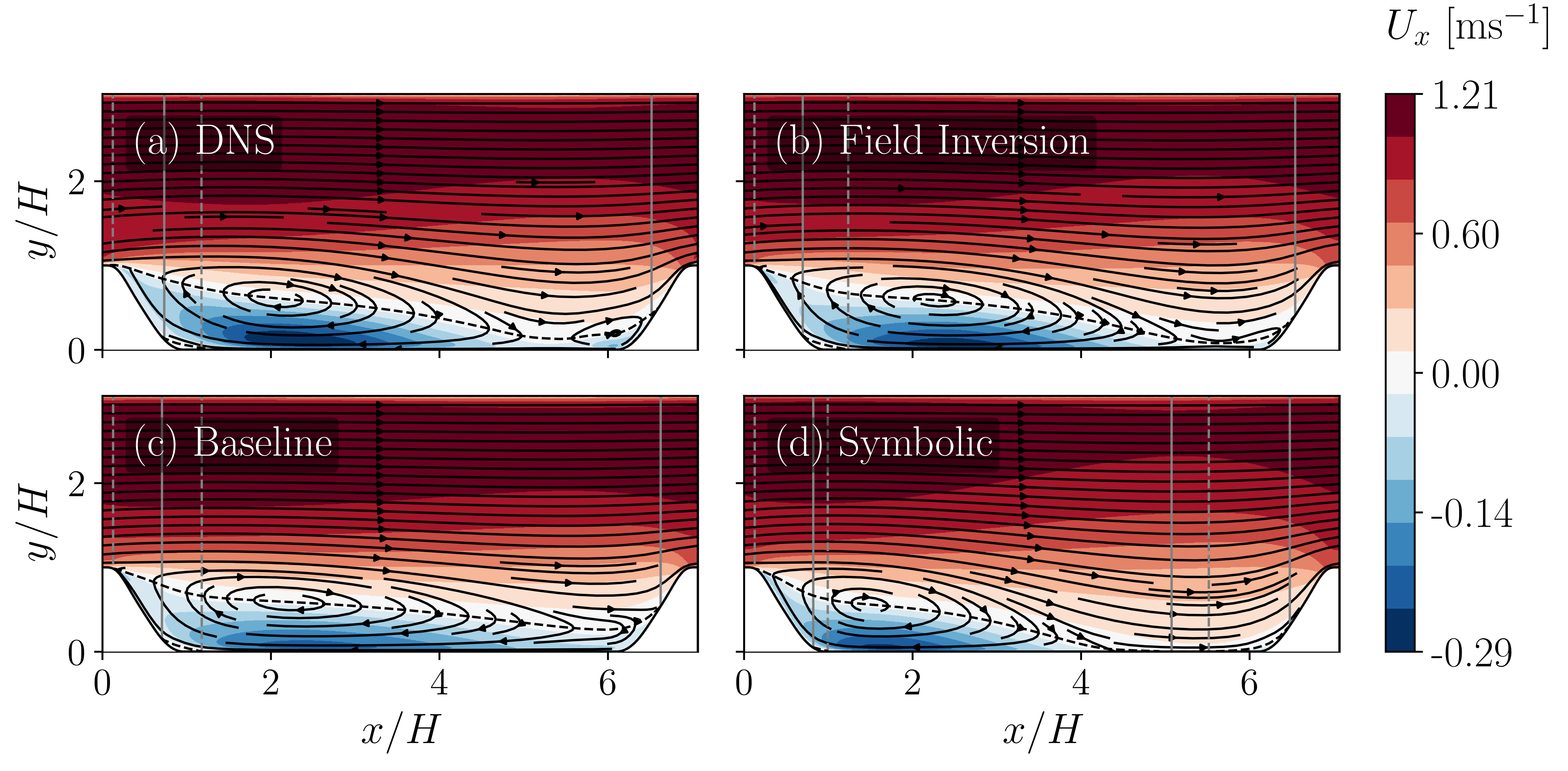}
    \caption{Streamwise velocity $U_x$ contours and streamlines at $\alpha=0.5$ for (a) \ac{DNS}, (b) field inversion, (c) the baseline model, and (d) the symbolic model. The gray dashed and solid vertical lines indicate the separation and reattachment locations, respectively.}
    \label{fig:bubble}
\end{figure}

% second edit (NAKD comments)
Figure~\ref{fig:bubble} further compares the streamwise velocity contours and streamlines at $\alpha=0.5$ for (a) the \ac{DNS}, (b) field inversion, (c) baseline model, and (d) symbolic model. The symbolic model predicts two separate recirculation bubbles, which are also predicted by the large- and small-KANs, as well as the \ac{NN}. The second, smaller bubble near $x/H \approx 6$ is barely visible in the streamlines. Its separation and reattachment locations, identified from the sign change of the wall shear stress, are therefore marked by the gray dashed and solid vertical lines, respectively. In contrast, the \ac{DNS}, field inversion, and baseline model show a single continuous recirculation region. In what follows, the reattachment-length errors for the large- and small-KANs, symbolic model, and \ac{NN} at $\alpha=0.5$ are calculated using the first reattachment location.

\begin{figure}[t]
    \centering
    \includegraphics[width=0.98\linewidth]{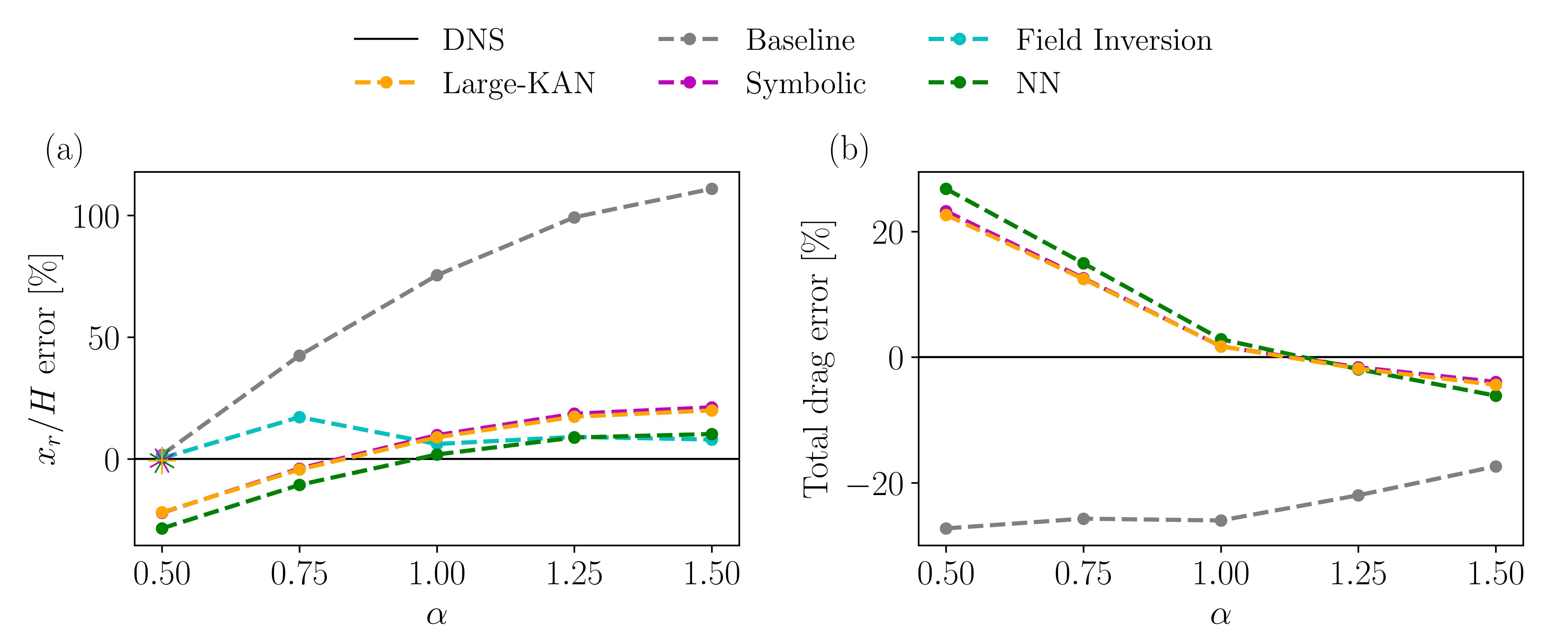}
    \caption{Relative error of (a) the reattachment length $x_r/H$ and (b) the total drag with respect to the \ac{DNS} for all geometries. The learned models are trained on $\alpha = 1.0$, and field inversion is performed for each geometry separately. At $\alpha = 0.5$, the learned models predict two recirculation bubbles: dots mark the end of the first bubble and asterisks the end of the second.}
    \label{fig:gen_errors}
\end{figure}

Figure~\ref{fig:gen_errors}(a) shows the reattachment-length errors calculated from the values listed in Table~\ref{tab:reattachment_and_body_force}. The baseline error increases with $\alpha$, from $2\%$ to $111\%$. The learned models substantially reduce this error for $\alpha \geq 0.75$, but their predictions show a dependence on hill geometry. They underpredict the reattachment length on steeper hills and overpredict it on gentler hills. At $\alpha = 0.5$, the learned models underpredict the reattachment length by $22\%$ to $29\%$ based on the first reattachment location. However, when the two bubbles are treated as a single recirculation region and the second reattachment location is used, the errors fall below $1\%$, as marked with asterisks in Fig.~\ref{fig:gen_errors}(a) and given in parentheses in Table~\ref{tab:reattachment_and_body_force}. At $\alpha = 1.5$, the learned models overpredict the reattachment length by up to $21\%$ for the large-KAN and symbolic model and $10\%$ for the \ac{NN}. In contrast, field inversion gives relatively consistent errors across the geometries. Moreover, the reattachment lengths predicted by the large-KAN, symbolic model, and \ac{NN} each vary little for $\alpha \geq 0.75$, as shown in Table~\ref{tab:reattachment_and_body_force}. 

In addition to the reattachment length, Fig.~\ref{fig:gen_errors}(b) compares the total drag, represented by the body force required to maintain the bulk velocity corresponding to $Re=5600$. The baseline underpredicts the drag for all geometries by $17\%$ to $27\%$. The learned models predict the drag within about $6\%$ for $\alpha \geq 1.0$, but overpredict it on the steeper hills by $12\%$ to $15\%$ at $\alpha = 0.75$ and $23\%$ to $27\%$ at $\alpha = 0.5$. These trends are consistent with the underprediction of $k$ by the baseline and its overprediction by the learned models on the steeper hills, with higher $k$ generally leading to higher eddy viscosity. For field inversion, the body force is fixed to the \ac{DNS} value, so its drag is not an independent prediction.

Overall, the baseline underpredicts $k$ and the total drag across all geometries, with increasingly delayed reattachment as $\alpha$ increases. Field inversion consistently improves the flow predictions, demonstrating the effectiveness of correcting the $P_k$ term across the considered geometries. The large-KAN, symbolic model, and \ac{NN} exhibit similar generalization behavior, with reduced accuracy on the steeper hills and relatively little variation in their predicted reattachment lengths across geometries. These observations suggest that the generalization limitations may be related to the common input features $(I_1,I_2)$ and training on a single geometry rather than the model architecture alone. Further investigation across additional geometries is needed to better understand these limitations. Notably, the symbolic model remains practically indistinguishable from the large-KAN across all geometries, demonstrating that symbolic extraction preserves both the accuracy on the training geometry and the predictions on unseen geometries.

\section{Conclusions}
\label{sec: Conclusion}

This study proposed a three-stage framework for obtaining closed-form turbulence corrections from \textit{a posteriori} trained \acp{KAN}. The framework was applied to a multiplicative correction of the \ac{TKE} production term in the $k$-equation of the $k$--$\omega$ \ac{SST} model, with the correction expressed as a function of the two invariants $I_1$ and $I_2$. In Stage~I, a \ac{KAN} was trained \textit{a posteriori} using discrete adjoint gradients to improve the \ac{RANS} velocity predictions. The trained network was subsequently compressed through a separate \textit{a priori} procedure in Stage~II, followed by symbolic extraction in Stage~III. This separation allows flow accuracy to be prioritized during the computationally expensive adjoint-based training, while regularization, pruning, and symbolic function selection are handled separately.

The framework was demonstrated on the parameterized periodic hill flow at $Re=5600$, using one geometry for training and four unseen hill geometries for evaluating generalization. On the training geometry, the \ac{KAN} substantially improved the baseline velocity predictions, achieving performance comparable to that of the \ac{NN} trained with the same adjoint-based procedure. The \ac{TKE} predictions also improved, although only velocity was included in the training objective. The \textit{a posteriori} trained large-KAN also provided input--output data for subsequent compression and symbolic extraction, with the correction mapping already optimized for flow accuracy. The compressed small-KAN retained the predictions of the original network, and the final symbolic model, consisting of three symbolic functions with 11 affine coefficients, produced practically indistinguishable flow predictions. These results demonstrate that the \textit{a posteriori} trained correction can be represented by a compact closed-form expression without a noticeable loss of predictive accuracy.

On the unseen geometries, the symbolic model continued to reproduce the predictions of the original large-KAN, demonstrating that symbolic extraction also preserves its generalization behavior. The learned models improved the baseline predictions for most geometries, although their performance deteriorated on the steepest hill, where they overpredicted $k$ and produced premature reattachment. The large-KAN, symbolic model, and \ac{NN} exhibited similar generalization behavior, including relatively little variation in their predicted reattachment lengths across geometries. This suggests that the observed limitations may be related to the selected input features and training on a single geometry rather than the model architecture alone. Furthermore, the different correction fields obtained by field inversion, the \ac{KAN}, and the \ac{NN}, despite their similar flow predictions on the training geometry, highlight the non-uniqueness of the correction problem.

Overall, the results demonstrate the potential of combining adjoint-based \textit{a posteriori} training with \ac{KAN}-based symbolic extraction to obtain interpretable turbulence corrections while preserving the predictive performance of the trained model. Future work should investigate training across multiple geometries and additional input features to improve generalization. The framework could also be extended to more general turbulence corrections, such as corrections to the \ac{RST} anisotropy. Further evaluation on other separated flows and more complex configurations is also needed to assess the broader applicability of the proposed framework.

\begin{acknowledgments}
N. A. K. D. acknowledges support by ERC grant (CONTEXT, GA no. 101161294).
\end{acknowledgments}

\section*{Data Availability}
The \ac{DNS} data that support the findings of this article are openly available \cite{Xiao2020, Laizet2021}. The \ac{RANS} results and trained models are available from the authors upon reasonable request.
% The data used in the current study are available from the corresponding author on reasonable request.

\appendix*
\section{Detailed Results for All Geometries}
\label{Appendix 1}

\begin{figure}[h]
    \centering
    \includegraphics[height=0.6\linewidth]{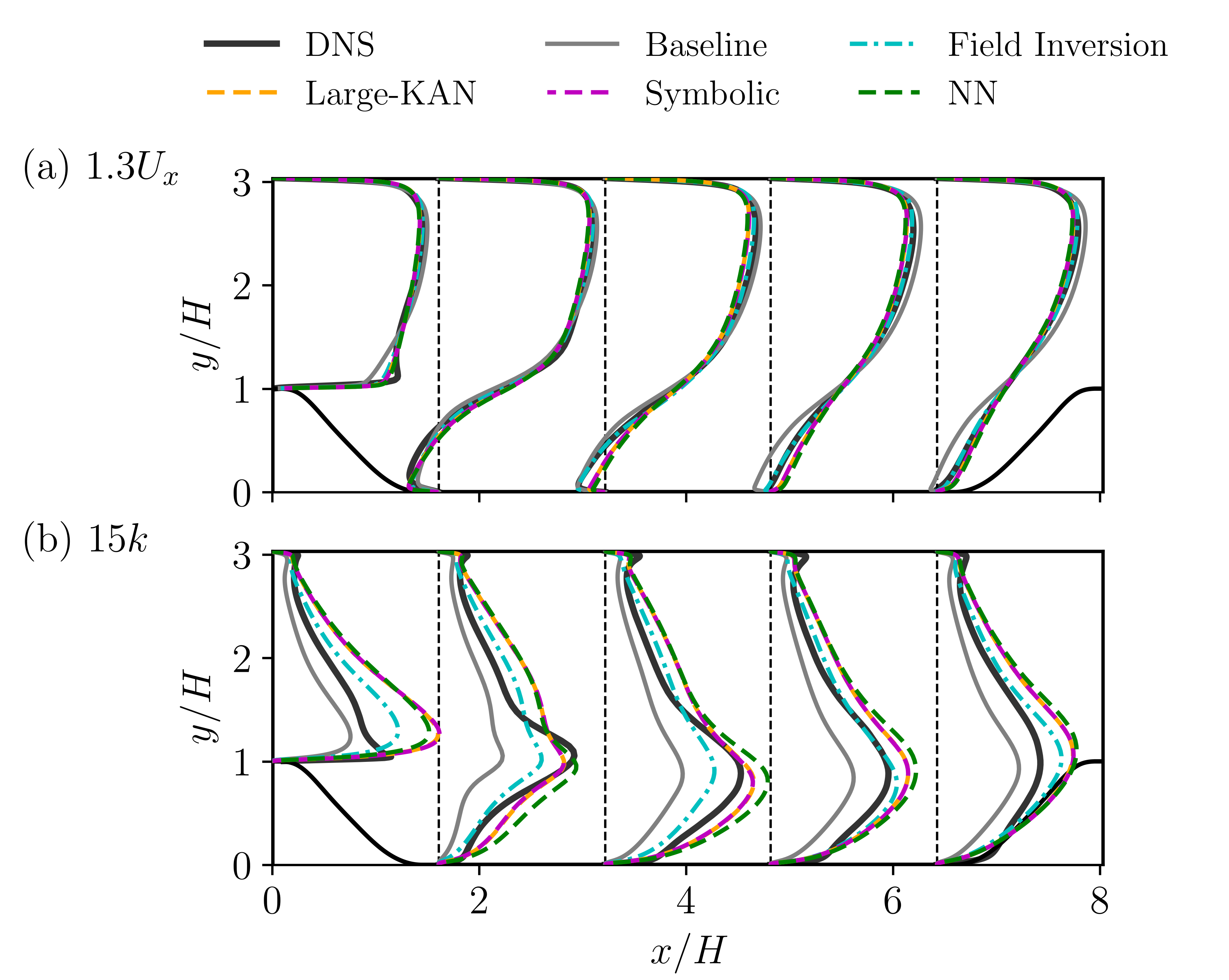}\\
    \caption{Vertical profiles of (a) $U_x$ and (b) $k$ at five streamwise positions for the \ac{DNS}, the baseline model, field inversion, the large-KAN, the symbolic model, and the \ac{NN} at $\alpha = 0.75$. The learned models are trained on $\alpha = 1.0$. The profiles are scaled by the factors indicated in each panel.}
    \label{fig:gen_profiles_075}
\end{figure}

\begin{figure}[h]
    \centering
    \includegraphics[height=0.6\linewidth]{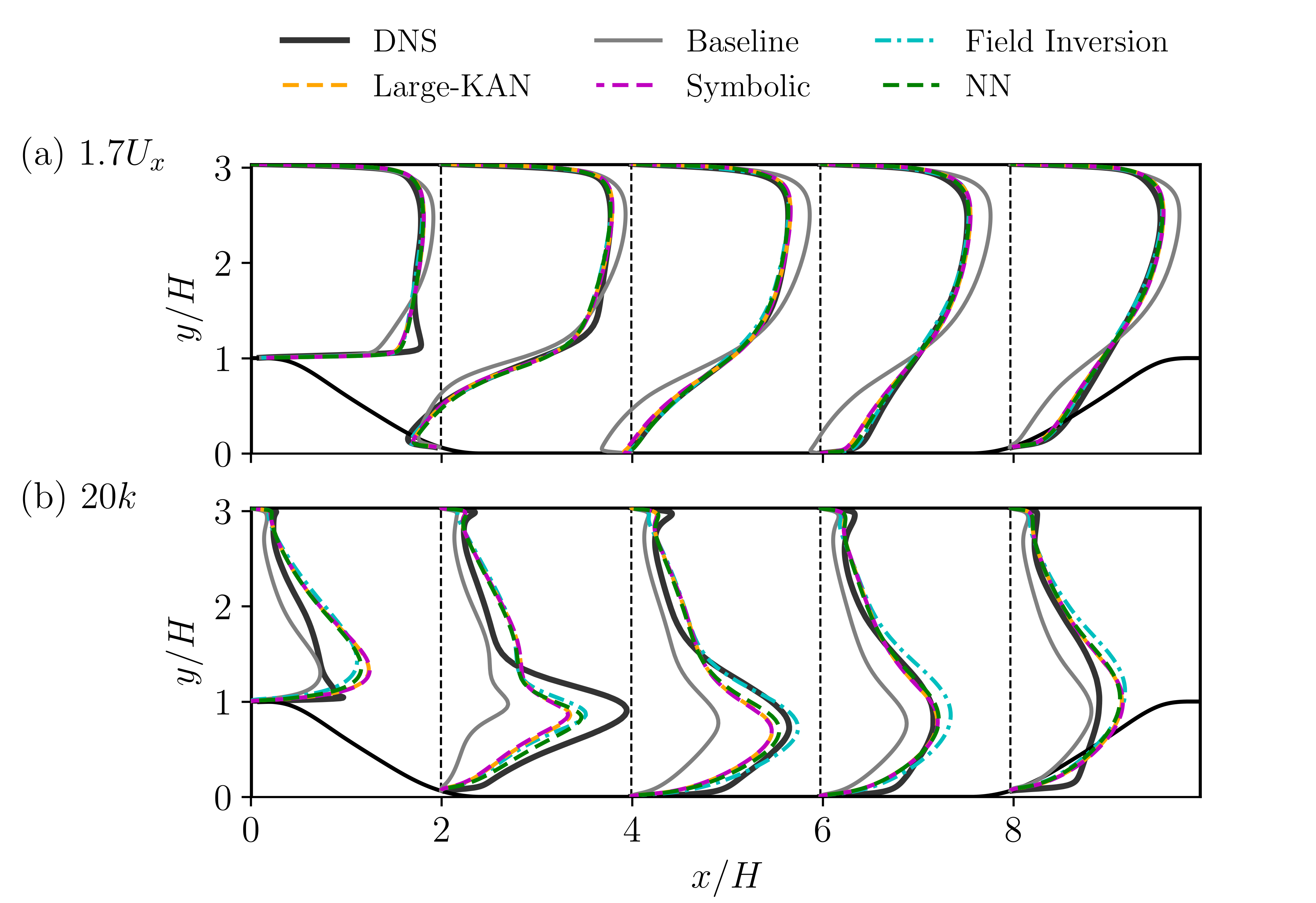}\\
    \caption{Vertical profiles of (a) $U_x$ and (b) $k$ at five streamwise positions for the \ac{DNS}, the baseline model, field inversion, the large-KAN, the symbolic model, and the \ac{NN} at $\alpha = 1.25$. The learned models are trained on $\alpha = 1.0$. The profiles are scaled by the factors indicated in each panel.}
    \label{fig:gen_profiles_125}
\end{figure}

This appendix provides more detailed results for Secs.~\ref{sec:training_case} and~\ref{sec:generalizability}. Table~\ref{tab:reattachment_and_body_force} lists the reattachment length $x_r/H$ and the body force $f^{\mathrm{body}}$ of all models on the five geometries, from which the errors in Fig.~\ref{fig:gen_errors} are calculated. Figures~\ref{fig:gen_profiles_075} and~\ref{fig:gen_profiles_125} show the vertical profiles of $U_x$ and $k$ for the intermediate geometries, $\alpha = 0.75$ and $\alpha = 1.25$. They complement the profiles for $\alpha = 0.5$ and $\alpha = 1.5$ in Figs.~\ref{fig:gen_profiles_05} and~\ref{fig:gen_profiles_15}.

\begin{table}[h]
    \centering
    \footnotesize
    \caption{Reattachment length $x_r/H$ and body force $f^{\mathrm{body}}$ for all models and geometries. At $\alpha = 0.5$, the values in parentheses refer to the second reattachment location of the learned models. For field inversion, $f^{\mathrm{body}}$ is fixed to the \ac{DNS} value. The small-KAN is omitted because its predictions are practically indistinguishable from those of the large-KAN.}
    \label{tab:reattachment_and_body_force}
    \begin{ruledtabular}
    \begin{tabular*}{\linewidth}{@{\extracolsep{\fill}} l l S S S S S @{}}
    % \begin{tabular}{l l S S S S S}
        % \toprule
        & Case & {$\alpha=0.5$} & {$\alpha=0.75$} & {$\alpha=1.0$} & {$\alpha=1.25$} & {$\alpha=1.5$} \\
        \midrule
        \multirow{6}{*}{\rotatebox{90}{\scriptsize\shortstack{$x_r/H$\\[2pt]$[\mathrm{-}]$}}}
          & DNS             & 6.52          & 5.06 & 4.40 & 4.09 & 4.01 \\
          & Baseline        & 6.63          & 7.21 & 7.72 & 8.15 & 8.46 \\
          & Field inversion & 6.54          & 5.93 & 4.67 & 4.46 & 4.33 \\
          & Large-KAN       & {5.09 (6.48)} & 4.84 & 4.79 & 4.80 & 4.81 \\
          & Symbolic        & {5.08 (6.48)} & 4.86 & 4.83 & 4.85 & 4.86 \\
          & NN              & {4.66 (6.47)} & 4.52 & 4.48 & 4.45 & 4.42 \\
        \midrule
        \multirow{6}{*}{\rotatebox{90}{\scriptsize\shortstack{$f^{\mathrm{body}}\times 10^{3}$\\[2pt]$[\mathrm{m/s^2}]$}}}
          & DNS             & 14.229 & 12.281 & 10.861 & 9.123 & 7.681 \\
          & Baseline        & 10.352 &  9.125 &  8.039 & 7.118 & 6.346 \\
          & Field inversion & 14.229 & 12.281 & 10.861 & 9.123 & 7.681 \\
          & Large-KAN       & 17.452 & 13.810 & 11.049 & 8.958 & 7.343 \\
          & Symbolic        & 17.536 & 13.824 & 11.048 & 8.976 & 7.378 \\
          & NN              & 18.042 & 14.116 & 11.172 & 8.949 & 7.210 \\
        % \bottomrule
    \end{tabular*}
    \end{ruledtabular}
    % \end{tabular}
\end{table}

% \nocite{*}

\clearpage
\bibliography{apssamp}% Produces the bibliography via BibTeX.

\end{document}